%% file: main.tex
\documentclass[sigconf, nonacm, screen, 10pt]{acmart}

\usepackage{xcolor}
\usepackage{xurl}
\usepackage{pifont}
\usepackage{marvosym}
\usepackage{hyperref}
\usepackage{hyperxmp}
\usepackage{amsthm}
\usepackage{booktabs}
\usepackage[ruled]{algorithm2e}
\usepackage{algpseudocode}
\usepackage{enumerate}
\usepackage[english]{babel}
\usepackage{bm}
\usepackage{amsmath}

\usepackage{amssymb}
\usepackage{xspace}
\usepackage{multirow}
\usepackage{threeparttable}
\usepackage{float}
\usepackage{flafter}
\usepackage{comment}
\usepackage[skip=12pt]{caption}
\usepackage{subcaption}
\usepackage{graphicx}
\usepackage{ulem}
\usepackage{verbatim}

 \newtheorem{lemma}{Lemma}

\def\fig{Fig.\xspace}
\def\eqn{Eq.\xspace}

\def\ie{{\textit{i.e.}\xspace}}
\def\eg{{\textit{e.g.}\xspace}}

\def\etc{{\textit{etc}\xspace}}

\newcommand{\head}[1]{{\noindent \textbf{#1:}}}

\graphicspath{{./pdf/}}
\DeclareGraphicsExtensions{.pdf,.jpeg,.png}

\newcommand{\A}{\noindent\ding{182} }
\newcommand{\B}{\noindent\ding{183} }
\newcommand{\C}{\noindent\ding{184} }
\newcommand{\D}{\noindent\ding{185} }

\def\sysname{\texttt{Loom}\xspace}
\def\enginename{\texttt{ARTrace}\xspace}
\begin{document}

\title[\sysname]{\sysname: Leveraging In-situ Smart Speakers for Scalable Neural Floorplan Inference }

\author[Sheng Lyu, Yuemin Yu, Chenshu Wu]
{Sheng Lyu, Yuemin Yu, Chenshu Wu\texorpdfstring{\textsuperscript{\Letter}}{}}
\affiliation{\institution{Department of Computer Science, The University of Hong Kong}
  \country{}
  Email: \{shenglyu, yuyuemin\}@connect.hku.hk, chenshu@cs.hku.hk
}

\renewcommand{\shortauthors}{\sysname}

\begin{abstract}

Accurate indoor floorplans are foundational for emerging smart home applications. Yet, acquiring this geometry typically relies on intrusive dedicated hardware or active crowdsourced scanning, rendering widespread adoption impractical. In this paper, we present \sysname, the first neural floorplan inference system that recovers room geometry using in-situ, commodity smart speakers without any active user intervention. However, translating sparse, stationary acoustic signals into geometric boundaries is a highly ambiguous, ill-posed inverse problem. \sysname breaks this physical barrier through three core innovations. First, we formulate the layout reconstruction as a physics-guided conditional generation task. At its core, we design a proxy network to model acoustic propagation and constrain the structural search space.
Second, we opportunistically
leverage channels from mobile interactions as dynamic acoustic observations, unlocking multi-view spatial parallax without dense spatial sampling.
Third, we introduce a geometry-free acoustic calibration and multi-session inference pipeline that bridges the sim-to-real gap and progressively refines reconstructions in unseen real-world rooms.
Extensive evaluations show that \sysname achieves an SSIM of 0.83 in furnished rooms. We believe \sysname will pave the way for the ubiquitous spatial intelligence.

\end{abstract}

\maketitle

\input{body_v2.tex}

\normalem
\bibliographystyle{ACM-Reference-Format}
\bibliography{refs}

\input{appendix}

\end{document}

%% file: body_v2.tex
\begin{figure}[t]
    \centering
    \includegraphics[width=.9\linewidth]{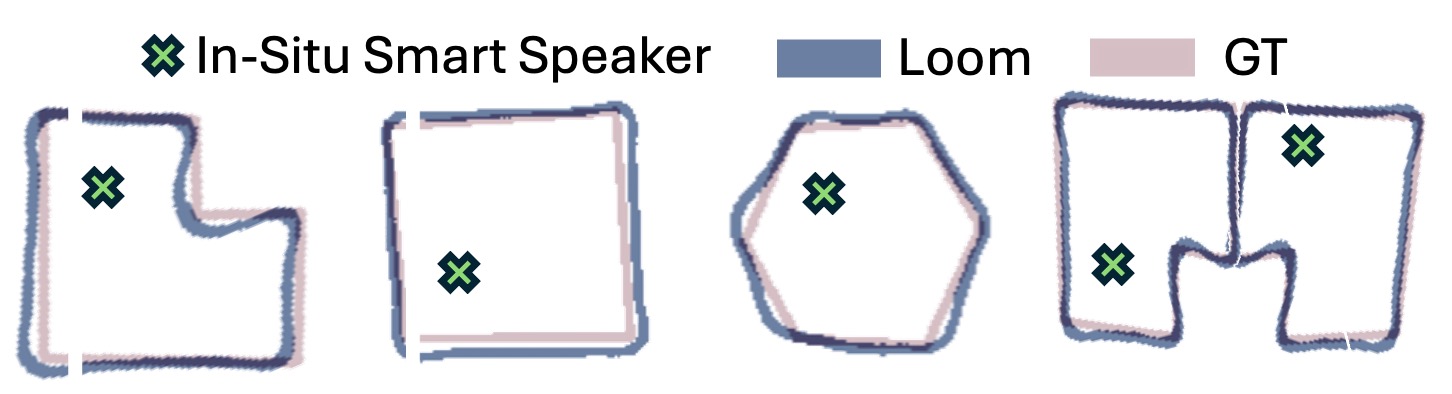}
    \caption{\sysname repurposes the in-situ smart speaker for floormap inference.}
    \label{fig:preface}
\end{figure}

\section{Introduction}

As our homes undergo a remarkable transformation towards \textit{spatial intelligence} \cite{kalivarathan2025intelligence, gupta2021embodied}, future smart systems are expected to move beyond simple command execution to \textit{perceive}, \textit{interpret}, and perform \textit{spatial reasoning} within their physical context \cite{ouyang2025spacer, ma20253dsrbench, chen2024spatialvlm}. For instance, when a user simply commands "turn on the light," a truly intelligent assistant should localize the direction of the voice and cross-reference it with the physical room layout to determine the zone, eliminating the need for rigid device labels.
Central to realizing this vision is an awareness of the indoor geometry, specifically the floorplan, which provides the essential map and coordinate system for all context-aware interactions.

Despite this necessity, one striking paradox is that the current computing infrastructure in smart homes is spatially blind.
Fundamentally, this blindness stems from the fact that these IoT devices are not equipped with the ability to sense the space, remaining oblivious to the geometric environment they inhabit.
This leads to an isolated ecosystem where floorplan acquisition is completely decoupled from daily perception performed by in-situ devices.
Concretely, current approaches for acquiring room geometry rely predominantly on two routes: dedicated instrumentation such as LiDARs \cite{liu2018floornet, chen2019floor, liu2024polyroom, xu2024fri, liu2025cage} and depth cameras \cite{lambert2022salve, jiang2022lgt}, or crowdsourced mobile scanning \cite{gao2014jigsaw, zhou2017batmapper, zhou2017acoustic, meng2022batmapper}. However, both routes present major obstacles to scalable adoption. On the one hand, integrating specialized mapping hardware incurs prohibitive costs, and deploying such dedicated sensors in private domestic spaces is considered \textit{intrusive}. On the other hand, crowdsourced approaches are difficult to scale, as they often rely on occupants' \textit{active} and \textit{tedious} cooperation to manually perform dense sweeps \cite{wang2023leto, yang2023maplearn, elhamshary2018justwalk}.
Such reliance on time-consuming actions inevitably leads to massive friction in user compliance. Consequently, there is an urgent need for a scalable solution that can recover floorplans automatically, without requiring additional hardware or excessive user intervention.

To build such a solution, we must reuse an existing infrastructure that has already been woven into our domestic fabric. Fortunately, we observe an opportunity in smart speakers (\eg, Amazon Echo, Google Home), which have emerged as the \textit{de facto} central control hubs \cite{grandview2023smartspeaker}. It is observed that over 57\% of U.S. households own at least one smart speaker \cite{sacinsight2025top10}, where nearly half will own more than one device \cite{InfiniteDial2024}. In other words, smart speakers have become virtually ubiquitous and accessible indoor infrastructure, offering a unique platform to infer room geometry without introducing new hardware. Meanwhile, among various modalities like Wi-Fi, acoustics strike a great balance between resolution, ubiquity, and multipath reflections, rendering it a promising modality for capturing the spatial semantics indoors.

Motivated by these, we naturally ask: \textit{Can we decode the floor map via the in-situ smart speakers? }
In this paper, we propose \sysname, the first scalable neural floorplan inference system with pervasive in-situ smart speakers.
Unlike active crowdsourcing, \sysname opportunistically reuses the sound recordings from COTS smart speakers with minimal user intervention, as shown in \autoref{fig:preface}. However, transforming a set of passive acoustic signals into an accurate floorplan is a highly underdetermined and indirect problem, which embodies multiple challenges as follows:

\head{$\blacksquare$ Ambiguity in Structural Inference}
Transforming acoustic observations into an accurate floorplan inevitably embodies an ill-posed inverse problem. Unlike vision sensors that capture explicit spatial semantics, a microphone collapses intricate spatial interactions into a highly compressed 1D temporal recording. While advanced neural methods \cite{luo2022learning, zhao2023nerf2, chi2024rf, lu2024newrf, lan2024acoustic} enable us to instead view the full acoustic responses as a high-dimensional encoding of the whole space, these methods primarily focus on the forward mapping, \ie, learning to synthesize a signal from a known space, leaving the geometric information implicitly entangled.
In fact, the mapping from acoustics to geometry is intrinsically \textit{one-to-many}: a single acoustic echo could be explained by many possible layouts. This inversion introduces a deep ambiguity and intrinsic uncertainty absent in forward field synthesis.
Without explicit structural priors to bound a valid solution space, naive optimization or search over a boundless continuous space is computationally infeasible.
To address this, we formulate \sysname as a physics-guided conditional generation task, by decomposing the complicated inverse problem into modeling of two complementary distributions, \ie, acoustic physics likelihood and geometry prior.
To learn spatial semantics, we design a proxy network that maps acoustic signals to explicit proxy conditions. Concurrently, we utilize a latent diffusion network to learn the structural priors of valid indoor geometries. By constraining the solution space, \sysname effectively eliminates structurally invalid layouts and confines the search space.

\head{$\blacksquare$ Limited Geometric Observability}
Traditional reconstruction methods obtain spatial diversity by moving the sensing platform, such as through handheld scanning~\cite{meng2022batmapper}, spinning radars~\cite{lai2025radar}, or mobile robots~\cite{xu2020edge, liu2025cage}. Such mobility exposes the sensors to complementary views of the environment, which are essential for constraining spatial boundaries. In contrast, an in-situ smart speaker is typically deployed at a fixed location. From any single interaction, its microphone array observes only a limited subset of acoustic propagation paths. Measurements collected under similar source configurations are also highly redundant, leaving distant or occluded boundaries weakly constrained.
Our key insight is that user-device interactions naturally occur at varying locations relative to the smart speaker. \sysname treats acoustic observations accumulated across these unconstrained interactions as complementary, source-conditioned views of the environment. For each view, we jointly encode the array response and relative directional cues in the device-centric coordinate system and then aggregate the resulting representations to consolidate geometric evidence carried by different propagation paths. In this way, \sysname converts source-side mobility into multi-view spatial observability without moving the device or requiring a prescribed scanning path.

\head{$\blacksquare$ Adaptation to Heterogeneous Environments}
In real-world homes, room geometry is not the only factor governing acoustic responses. Commodity device drift, speaker-microphone frequency coloration, heterogeneous surface materials, and ambient noise all distort the measured acoustic responses, yet an unseen room offers no reference geometry or calibration target for supervised fine-tuning.
\sysname addresses this reference-free adaptation challenge in two complementary stages. First, differentiable acoustic calibration aligns simulated hardware and material
responses with commodity devices for cross-room transfer. Second, as daily interactions accumulate in a new room, \sysname blindly estimates its macroscopic reverberation
decay, modulates synthetic training acoustics to match that decay while preserving geometric multipath structure, and distills the proxy encoder against a frozen
clean-domain teacher with the geometry prior fixed. Multi-day observations are then fused via Product-of-Experts (PoE) score composition for steady continual refinement.

We conduct extensive experiments to validate \sysname. In furnished rooms, \sysname achieves 0.83 Structural Similarity Index (SSIM), 0.65 Boundary Intersection-over-Union (IoU), and 1.25\,m$^2$ Chamfer Distance, delivering 2.77$\times$ higher Boundary IoU and 46.0\% lower geometric error than the strongest baseline BatMapper \cite{zhou2017batmapper} while reducing error by 87.1\% over NAF \cite{luo2022learning}. In real-world deployments, acoustic calibration lifts Boundary IoU to 0.378, outperforming AIR \cite{hao2026acoustic} by 38.7\%, and one-week online adaptation further improves Boundary IoU by 31.9\% while cutting Chamfer error by 31.0\%.

\head{Contributions}
We summarize our contributions below.

\A \sysname leverages the in-situ smart speakers for scalable neural floormap inference, without moving the device or prescribing a room-scanning trajectory.

\B We translate the problem into a physics-guided conditional generation problem and decompose the ill-posed inverse problem into learnable components. We design a multi-task proxy network to model the acoustic propagation and a physics-guided latent diffusion model to generate the floormap.

\C We implement \sysname as a practical system and conduct extensive evaluation to show its efficacy. As a side product, we develop an acoustic-based differentiable ray tracing engine, named \enginename, that completely complies with the acoustic physics to support the data collection.

\section{Problem Scope}

\head{Role of Floormap}
Floorplans serve as the geometric foundation for spatial intelligence. They enable \textit{spatial diagnostics} for Wi-Fi root-cause analysis, localized HVAC \textit{control} tailored to room layout, and multi-appliance \textit{collaboration} by grounding user gestures in physical space. While these examples motivate floorplan awareness, developing specific downstream applications is outside our scope.

\begin{figure}[t]
    \centering
    \begin{minipage}{\linewidth}
        \begin{subfigure}
            {.24\linewidth}
            \includegraphics[width=\linewidth]{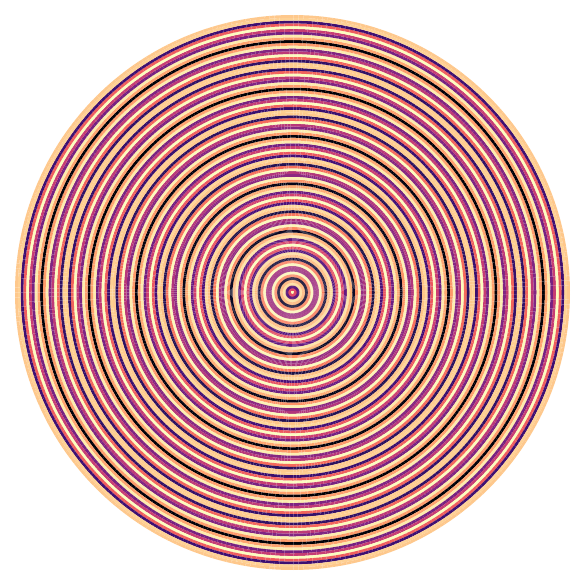}
            \caption{Reflection}
            \label{subfig:wavefield_reflect}
        \end{subfigure}\hfill
        \begin{subfigure}
            {.24\linewidth}
            \includegraphics[width=\linewidth]{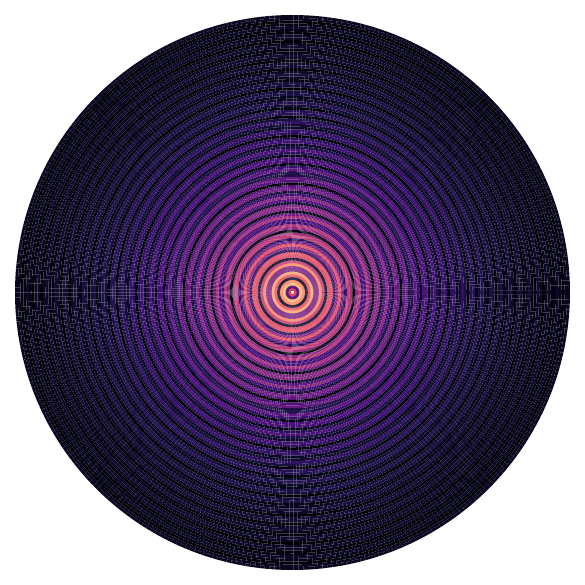}
            \caption{Absorption}
            \label{subfig:wavefield_absorb}
        \end{subfigure}\hfill
        \begin{subfigure}
            {.24\linewidth}
            \includegraphics[width=\linewidth]{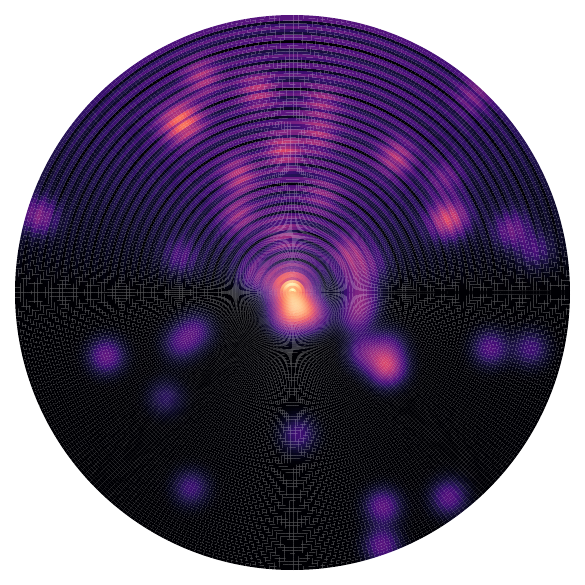}
            \caption{Diffusion}
            \label{subfig:wavefield_diffuse}
        \end{subfigure}\hfill
        \begin{subfigure}
            {.24\linewidth}
            \includegraphics[width=\linewidth]{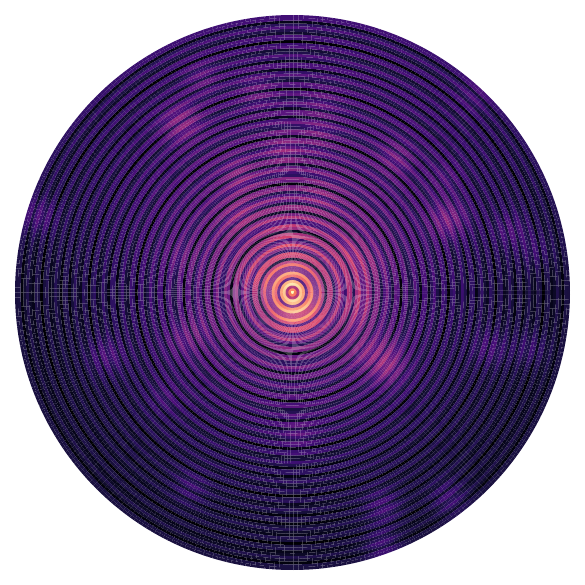}
            \caption{Combined}
            \label{subfig:wavefield_combine}
        \end{subfigure}\hfill

        \caption{Visualization of the Acoustic Wave Field.}
        \label{fig:acoustic_phy}
    \end{minipage}\hfill
\end{figure}

\head{Sensing Paradigm}
While capturing spatial geometry is vital, existing solutions \cite{meng2022batmapper, gao2014jigsaw, evers2018acoustic} predominantly dictate an \textit{active crowdsourcing} paradigm.
While effective, this paradigm requires either dedicated mobile hardware or an explicit mapping session in which a user follows a prescribed scanning procedure.

Conversely, \sysname reframes the floormap reconstruction task into a new problem space. We explore a complementary, interaction-driven sensing paradigm. Instead of moving the in-situ smart speakers, \sysname accumulates acoustic observations across user-device interactions occurring at different locations. We treat each observation as a source-conditioned acoustic view and aggregate these views in the device-centric coordinate system to progressively constrain the room geometry.
This brings three key benefits:
\A \head{Zero Hardware Cost} We repurpose existing pervasive infrastructure into an inference engine of the floormap, without requiring additional new hardware.
\B \head{Low-Effort Operation} The smart speaker remains fixed, and users are not required to trace room boundaries or follow a prescribed scanning trajectory.
\C \head{Non-Visual Modality} Compared with vision-based SLAM,
we employ a privacy-preserving alternative that has been widely adopted and woven into our daily lives for obtaining the geometry.
At a high level, \sysname can be deployed as an over-the-air update on existing smart speakers without any hardware modifications.
It will iterate its floorplan estimate as additional acoustic views become available, rather than requiring all measurements to be collected in a single mapping session.
We envision \sysname deployed as a foundational interface that bootstraps an embodied AI ecosystem.

\head{Limitations of Existing Work} Notably, \sysname faces a different problem space compared with existing approaches. To appreciate it, we first clarify why these works cannot be trivially adopted.
\A \textit{Neural-Field Rendering:} Recent advances in neural implicit representations have shown promise in modeling wireless/sound fields \cite{lan2024acoustic, luo2022learning, si2025explicit, zhao2023nerf2, lu2024newrf}. However, these methods fundamentally rely on a known global coordinate system to perform grid sampling and positional encoding, which is not even available in our problem settings. Instead, we only possess the relative acoustic measurements. Moreover, these methods struggle to generalize across unseen environments, as the underlying mechanism is to map the coordinates to the signal field, rendering it incapable of discovering the geometry of any unknown environments.
\B \textit{Differentiable Ray Tracing (DRT):} While DRT has been widely used to optimize acoustic parameters \cite{chen2025invertwin, orekondy2023winert, juterbock2025misuka, hoydis2023sionna}, it strictly requires a priori room boundaries to initialize the rays, compute interactions and backpropagate gradients. However, in our problem scope, the boundaries are the unknown information we aim to reconstruct.
\C Alternatively, many existing works benefit from rich priors, including 3D point clouds \cite{park2025diffusion, liu2018floornet}, and RGB images \cite{chen2024rfcanvas}. Conversely, \sysname does not incorporate any additional priors and operates only on acoustic modalities. Consequently, the system must learn to untangle complex spatial semantics merely from highly multiplexed, sparse acoustic echoes.
To this end, we have to design a new solution to resolve the problem.

\begin{figure}[t]
    \centering
        \begin{subfigure}{.25\linewidth}
            \includegraphics[width=\linewidth]{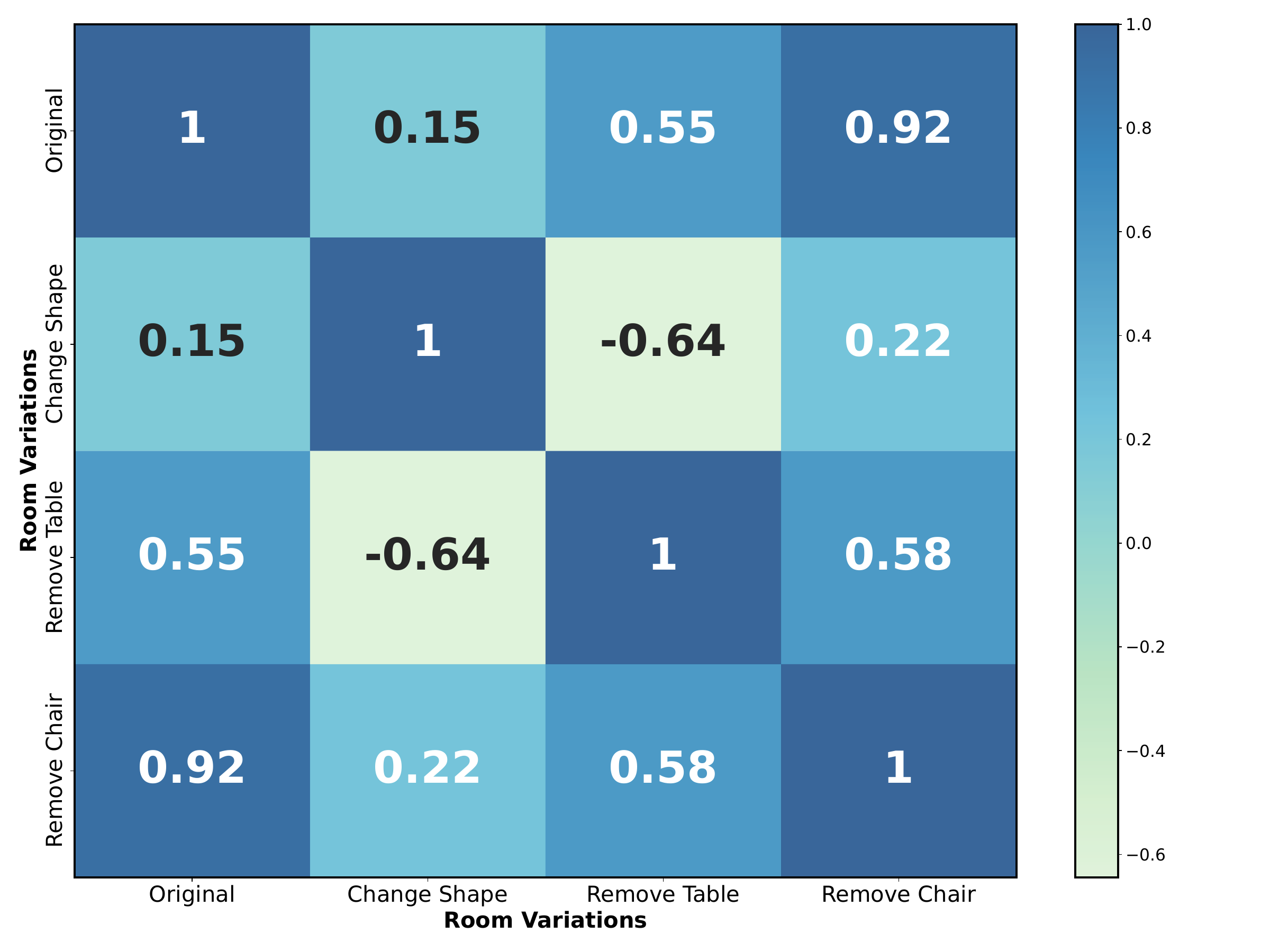}
            \caption{SM}
            \label{subfig:rir_cm}
        \end{subfigure}\hfill
        \begin{subfigure}{.74\linewidth}
            \includegraphics[width=\linewidth]{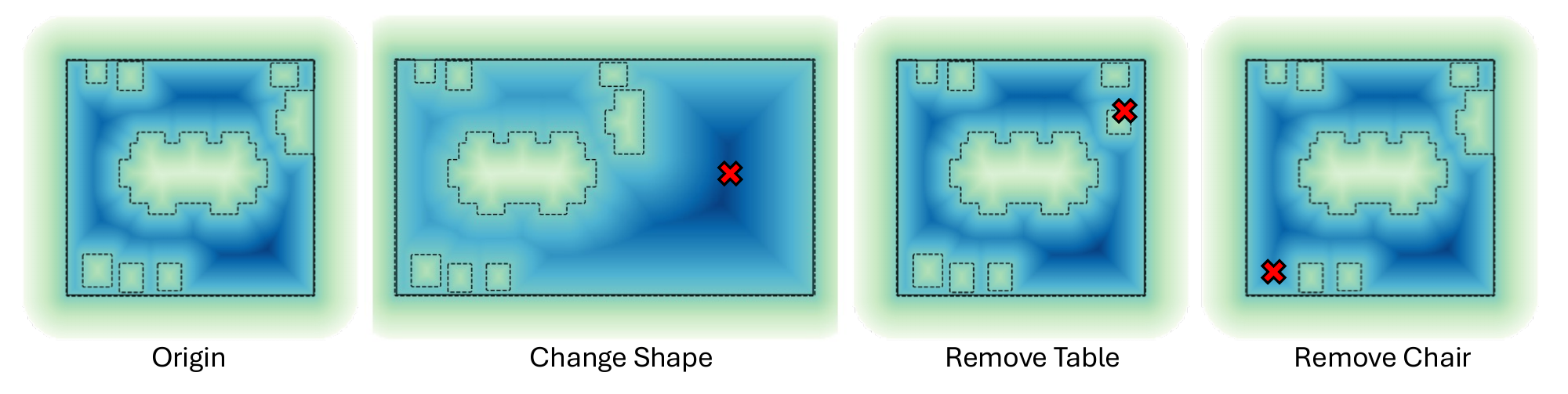}
            \caption{Floormap Variations}
            \label{subfig:rir_fv}
        \end{subfigure}\hfill
    \caption{Illustration of the influence of the room on RIR. (a): \rm{Similarity Matrix (SM) of RIRs with Different Variations of the Room}; \textbf{(b):} \rm{The variations in the floormap}}
    \label{fig: influence_rir}
\end{figure}
\section{Background}

The core problem lies in the bidirectional mapping between acoustic propagation and spatial information. In this section, we need to review how sound propagates in the room and how we practically represent the propagation.

\head{Reflection, Diffusion, Absorption}
Indoor sound propagation is governed by reflection, diffusion, and absorption \cite{lyu2025ase, kuttruff2016room}, as shown in \fig\ref{fig:acoustic_phy}. Incident waves lose part of their energy to surface absorption, reflect specularly off smooth walls, and scatter diffusely from irregular surfaces. Modeling these wave dynamics is essential because they encode the room layout inside received echoes.

\head{Room Impulse Response}
Spatial cues are encapsulated by the Room Impulse Response (RIR):
\begin{equation}
\label{eqn:rir}
    h(t, \theta) = \sum_{i}\left[\prod_j(1-\alpha_{i,j})\right]\cdot \sum_{k}S_{i,k}\delta(t-\tau_{ik})\delta(\Theta-\Theta_{ik}).
\end{equation}
Here $i$ indexes propagation paths, $j$ indexes surface bounces with absorption $\alpha_{i,j}$, $S_{i,k}$ and $\tau_{i,k}$ denote the scattering coefficient and delay of subpath $k$, and $\Theta = (\phi, \theta)$ captures the Angle of Arrival (AoA) in azimuth and elevation.

\head{RIR and Room Geometry}
While \eqn\ref{eqn:rir} implies that an RIR encodes spatial cues, it remains unclear how strongly it reflects room geometry. We therefore conduct a feasibility study that measures RIR sensitivity to structural perturbations at three scales, namely changing the room boundary layout, removing a large obstacle, and removing a small daily object, as shown in \fig\ref{fig: influence_rir}(b). We quantify the difference using an acoustic Similarity Matrix between RIRs. As shown in \fig\ref{fig: influence_rir}(a), altering the room shape strongly changes dominant multipath propagation, resulting in low similarity of 0.15. Removing a large object affects secondary reflections and occlusions, giving a moderate similarity of 0.55. Removing a small object causes a weaker but still detectable change, retaining a high similarity of 0.92. These results suggest that RIRs entangle multi-scale geometric information and are promising for geometry decoding.
However, the RIR still suffers from ambiguity and sparsity problems. In the following section, we will rigorously formulate this problem and present a novel framework to resolve them.

\begin{figure}[t]
    \centering
    \includegraphics[width=0.8\linewidth]{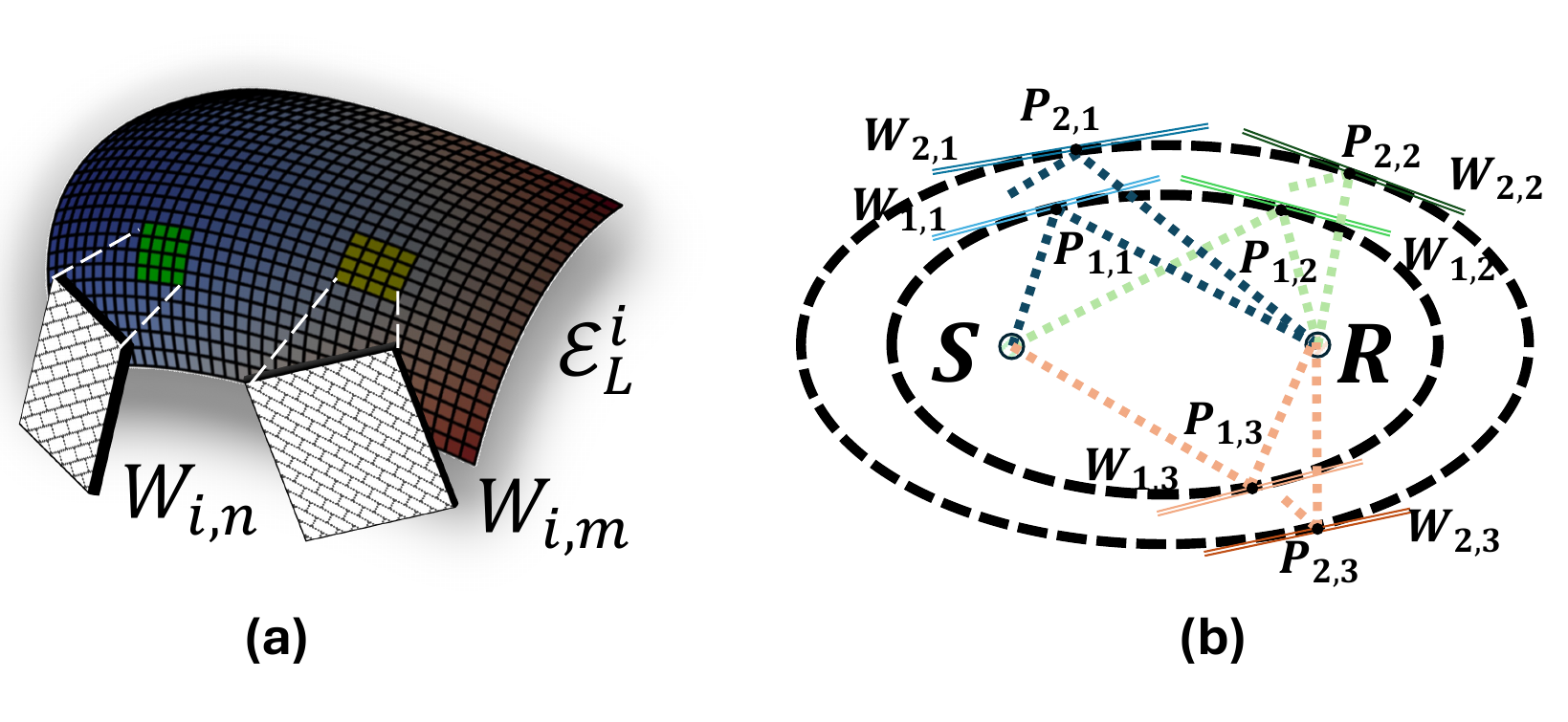}
    \caption{Illustration of the One-To-Many Problem.
    }
    \label{fig:one_to_many}
\end{figure}

\section{\sysname Design}

\subsection{Problem Formulation}

Given the geometry $\Omega = \{\Omega_i\}_{i=1}^N$, we define a forward physical operator $\mathcal{W}: \mathbb{R}^{N} \rightarrow \mathbb{R}^{M}$, which defines
\begin{equation}
    S_{\text{obs}} = \mathcal{W}(\Omega) + \eta,
\end{equation}
where $\eta$ is the noise and
$S_{\text{obs}}$ is the observed signals.

\head{Ambiguity Problem} We start from the ambiguity of the inverse transform of $\mathcal{W}$.
\begin{lemma}
    From a single point, the inverse operator $\mathcal{W}^{-1}$ is ill-posed. There exists an ambiguity set $\mathcal{E}_{\text{amb}}$ that satisfies
    \begin{equation*}
        \mathcal{W}(\Omega_i) \approx \mathcal{W}(\Omega_j) = S_{\text{obs}} \qquad \forall \Omega_i, \Omega_j \in \mathcal{E}_{\text{amb}}
    \end{equation*}
\end{lemma}

\begin{proof}
    In a single-device setup, the degrees of freedom in the scene vastly exceed the independent constraints provided by the sparse signals ($N \gg M$). By linearizing $\mathcal{W}$ at a local geometry $\Omega_0$, we obtain $\mathcal{W}(\Omega_0 + \Delta \mathbf{\Omega}) \approx \mathcal{W}(\Omega_0) + \mathbf{J} \Delta \mathbf{\Omega}$, where $\mathbf{J}$ is the Jacobian matrix of $\mathcal{W}$. Since $M \ll N$, $\mathbf{J}$ is inherently rank-deficient. By the Rank-Nullity Theorem, there exists a non-trivial null space $\mathcal{N}(\mathbf{J})$ with dimension $d \ge N - M$. For any perturbation vector $\boldsymbol{\delta} \in \mathcal{N}(\mathbf{J})$, the acoustic observation remains invariant: \(\mathcal{W}(\Omega_0 + \boldsymbol{\delta}) \approx \mathcal{W}(\Omega_0).\)
\end{proof}
Physically, the solution set is a continuous manifold. As shown in \fig\ref{fig:one_to_many}, the restriction of one single bounce forms a solution manifold $\mathcal{E}_L^i$. Any discrete point on this manifold represents a mathematically valid reflection candidate. For instance, two distinct candidates, $W_{i, m}$ and $W_{i, n}$ , lie on the same manifold $\mathcal{E}_L^i$. Both candidates yield identical acoustic path lengths, yet the geometry is different.
Consequently, without external priors, we cannot distinguish these structurally distinct layouts, rendering the naive inference intractable.
\begin{figure*}[t]
    \centering
    \includegraphics[width=.85\linewidth]{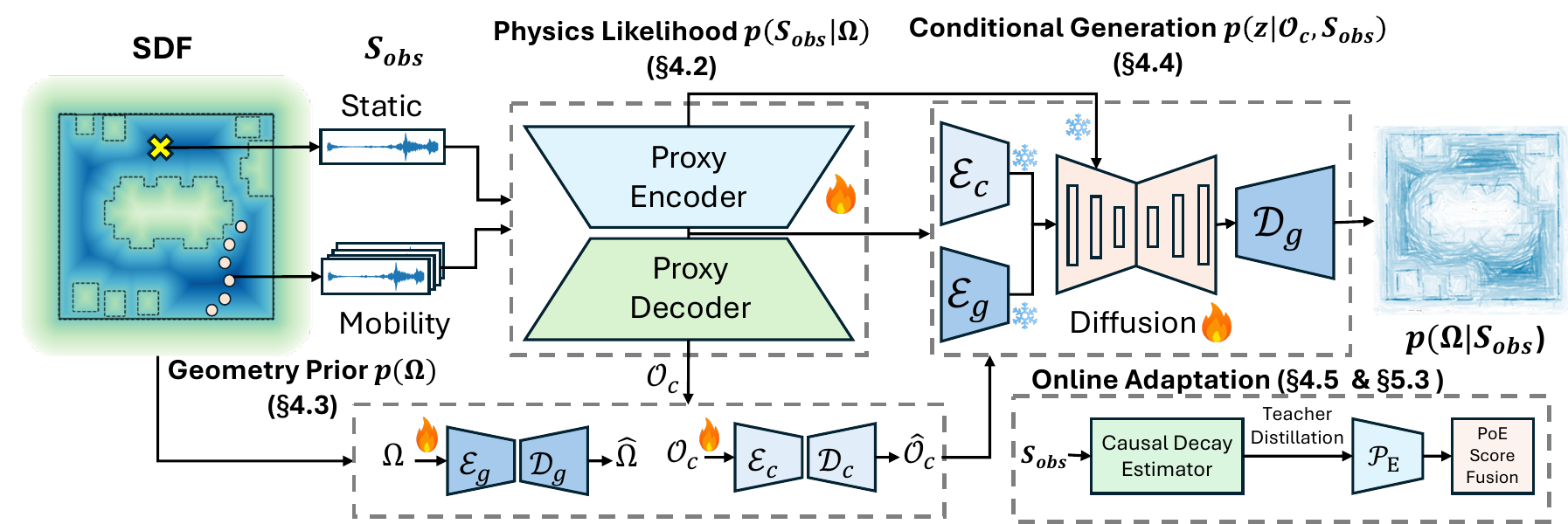}
    \caption{Overview Framework of \sysname}
    \label{fig:overall_frame}
\end{figure*}

To resolve the ambiguity, we adopt a probabilistic perspective. Instead of seeking a deterministic $\mathcal{W}^{-1}$, we formulate the reconstruction task as a conditional generation problem. Specifically, we aim to model a posterior $p(\Omega | S_{\text{obs}})$, where $\Omega$ is the geometry and $S_{\text{obs}}$ is the set of acoustic observation signals. Using Bayes' theorem, we decompose the intractable posterior into two distinct potentials:
\begin{equation}
    p(\Omega | S_{\text{obs}})  \propto \underbrace{p(S_{\text{obs}} | \Omega)}_{\text{Physical Likelihood}} \cdot \underbrace{p(\Omega)}_{\text{Geometry Prior}}.
    \label{eq:bayes_decomp}
\end{equation}
This decomposition allows us to address the two fundamental challenges of the task separately:
\begin{itemize}
    \item \textbf{Geometry Prior}: $p(\Omega)$ constrains the solution space to topologically valid floorplans, effectively narrowing down the search within the null space $\mathcal{N}(\mathbf{J})$.
    \item \textbf{Physics Likelihood}: $p(S_{\text{obs}} | \Omega)$ ensures the reconstructed geometry satisfies the wave propagation laws governed by $\mathcal{W}$.
\end{itemize}
Consequently, we transform an underdetermined inverse problem into the modeling of these two complementary distributions. We illustrate the overall framework in \fig\ref{fig:overall_frame}.

\head{Observation Signal} A critical challenge is the information sparsity of the input. Currently, the observation $S_{\text{obs}}$ is obtained from a single omnidirectional microphone, which collapses the spatial information into a 1D temporal signal. They inherently lack the differential information required to resolve local geometric details.
To address this, we draw inspiration from the inherent design of modern smart speakers. Unlike passive recording devices, smart speakers are designed for \textit{active human interaction}. They are typically equipped with microphone arrays to perform Sound Source Localization, determining the user's AoA \cite{wei2021estimating, wei2021inferring} to optimize beamforming. Concretely, we continuously collect a sequence of observations from routine trajectories:
\begin{equation}
    \mathcal{D} = \{ S_t \}_{t=1}^{T}, \qquad S_t = \mathcal{W}(\Omega; \mathbf{u}_t) + \eta_t,
    \label{eq:dynamic_measurement}
\end{equation}
where $\mathbf{u}_t$ denotes the measurement condition (\eg, relative source position, orientation, \etc.) at time $t$.
Stacking all measurements yields a composite forward operator
$\mathcal{W}_{1:T}(\Omega) = [\mathcal{W}(\Omega; \mathbf{u}_1),\ldots,\mathcal{W}(\Omega; \mathbf{u}_T)]$,
whose effective Jacobian has substantially higher rank than that of a single snapshot, thereby shrinking the ambiguity set.

\head{Representation of Floor Geometry}
Discrete masks suffer from the vanishing gradient problem in non-boundary regions \cite{de2025depth}, while vector graphs lack a differentiable topology. To address this, we incorporate the Signed Distance Field (SDF) to represent the floormap, which is defined as
\begin{equation}
    \omega(\mathbf{x}) =
    \begin{cases}
        -\operatorname{dist}(\mathbf{x}, \partial\Omega),  &\qquad \mathbf{x} \in  \Omega_{\text{in}} \bigcap  \Omega_{\text{furn}}^{c} \\
        0, &\qquad \mathbf{x} \in \partial \Omega \\
        \operatorname{dist}(\mathbf{x}, \partial\Omega), & \qquad \mathbf{x} \in  \Omega_{\text{out}} \bigcup  \Omega_{\text{furn}}
    \end{cases},
\end{equation}
where $\partial \Omega$ denotes the boundary, $\Omega_{\text{in}}$ denotes the indoor area and $\Omega_{\text{out}}$ is the outdoor area. $\Omega_{\text{furn}}$ is the furniture area while $\Omega_{\text{furn}}^{c}$ is its complementary area. This formulation ensures that the floormap is a continuous, differentiable scalar field.

\head{Coordinate System} In our problem settings, we do not have a global coordinate system under any circumstances. Instead, we adopt a strictly \textit{egocentric} coordinate system. The position of the smart speaker is fixed as the origin $(0,0,0)$. Accordingly, all geometric computations are calibrated with respect to the device's local frame of reference. Furthermore, as we do not have the global context, we start the inference of the floormap from a completely empty canvas, with no prior knowledge of the shape, position and orientations.

\begin{figure*}
    \centering
    \includegraphics[width=.9\linewidth]{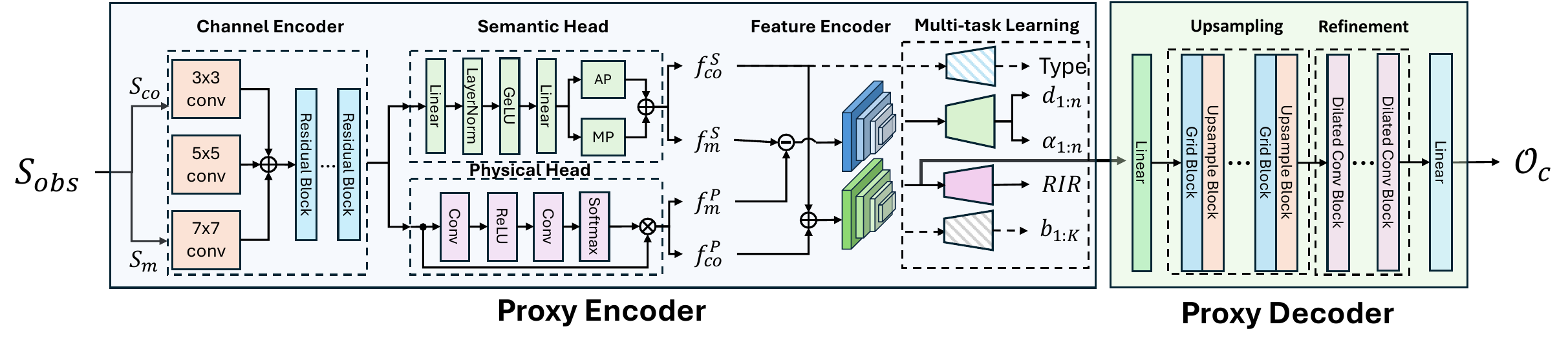}
    \caption{Framework of Proxy Model}
    \label{fig:proxy_frame}
\end{figure*}

\begin{figure}[t]
    \centering
    \includegraphics[width=.9\linewidth]{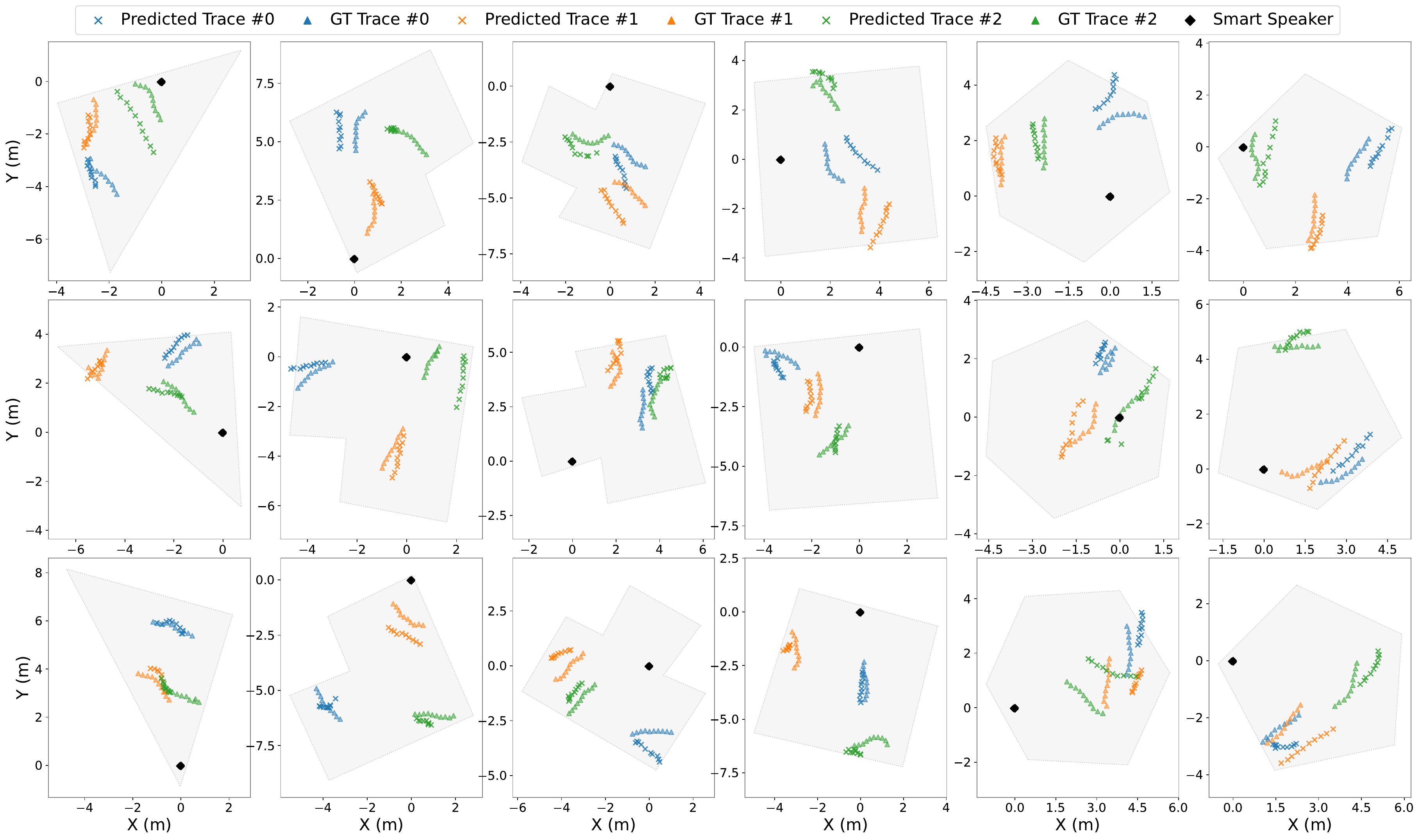}
    \caption{Trajectory Predictions of Proxy Model}
    \label{fig:traj_illu}
\end{figure}

\subsection{Physics Likelihood}
\label{subsec:physics_likelihood}
We start with the modeling of $p(S_{\text{obs}} | \Omega)$. However, the direct access to $p(S_{\text{obs}} | \Omega)$  is computationally intractable due to complex interactions in high-dimensional spaces, even with ray tracing. Consequently, we introduce a proxy condition $\mathcal{O}_{c}$ and further decompose it as
\begin{equation}
\label{eqn:S_Oc}
    p(S_{\text{obs}} | \Omega) = \int p(S|\mathcal{O}_{c}, \Omega) p(\mathcal{O}_{c}|\Omega)d\mathcal{O}_{c}.
\end{equation}

\begin{lemma}
    The estimation of $p(S_{\text{obs}} | \Omega)$ is equivalent to the modeling from the signal space to the condition space through a proxy model. Specifically, it requires learning the mapping:
    \[
    \mathcal{P}: S_{\text{obs}} \mapsto \mathcal{O}_{c}
    \]
\end{lemma}

\begin{proof}

    We can rewrite \(p(S_{\text{obs}}|\mathcal{O}_{c}, \Omega) \) as \(p(S_{\text{obs}}|\mathcal{O}_{c})\) as we assume the $\mathcal{O}_{c}$ restores the necessary spatial semantics to restore \(S_{\text{obs}}\). We reverse it as \(
    p(S_{\text{obs}}|\mathcal{O}_{c}) \propto p(\mathcal{O}_{c}|S_{\text{obs}}) / p(\mathcal{O}_{c})
    \), where we omit $p(S_{\text{obs}})$ as it is fixed constant. Then we can rewrite \eqn\ref{eqn:S_Oc} as
    \begin{equation}
    \begin{aligned}
         p(S_{\text{obs}} | \Omega) &\approx \int \frac{p(\mathcal{O}_{c}|S_{\text{obs}})}{p(\mathcal{O}_{c})} p(\mathcal{O}_{c}|\Omega)d\mathcal{O}_{c} \\&= \mathbb{E}_{\mathcal{O}_{c} \sim p(\mathcal{O}_{c}|\Omega)}\left[\frac{p(\mathcal{O}_{c}|S_{\text{obs}})}{p(\mathcal{O}_{c})}\right].
    \end{aligned}
    \end{equation}
    To this end, in order to model the physics likelihood, we are required to learn the projection from the observed measurements to the proxy condition $\mathcal{O}_{c}$.
\end{proof}

\head{Proxy Condition \(\mathcal{O}_{c}\)} Intuitively, the proxy condition serves two purposes. First, it should be a low-dimensional intermediary that bridges the raw signals with the fine-grained geometry. Moreover, recall that we start from a completely blank canvas to infer the floormap, the proxy condition should also provide a good initialization of the canvas. Motivated by these, we choose the binary \textit{occupancy map} as the proxy condition \(\mathcal{O}_{c}\), which abstracts essential structural elements and preserves critical physical semantics, including the boundaries, shape, and positions. Furthermore, such an occupancy map holds potential to reduce ambiguity in the inverse problem, acting as the spatial scaffold that can be refined by the subsequent stages via the geometry priors.

\head{Multi-Task Learning}
Notably, we design the encoder via multi-task learning:
\begin{equation}
    \mathcal{P}_{E}(S_{\text{obs}}) \mapsto (\hat{S}_{\text{co}}, \mathbf{\phi}, d, \text{Bounce}, \text{Room Type}).
\end{equation}
This multi-task design is motivated by two key insights. First, it encourages the encoder to learn richer spatial semantics by leveraging complementary supervisory signals. By jointly optimizing these objectives, the encoder is encouraged to capture spatial cues more effectively.
Second, these auxiliary physical tasks regularize the shared acoustic representation so that it remains stable under sparse observations and transfers reliably across heterogeneous acoustic domains.
\begin{figure}[t]
    \centering
    \includegraphics[width=.9\linewidth]{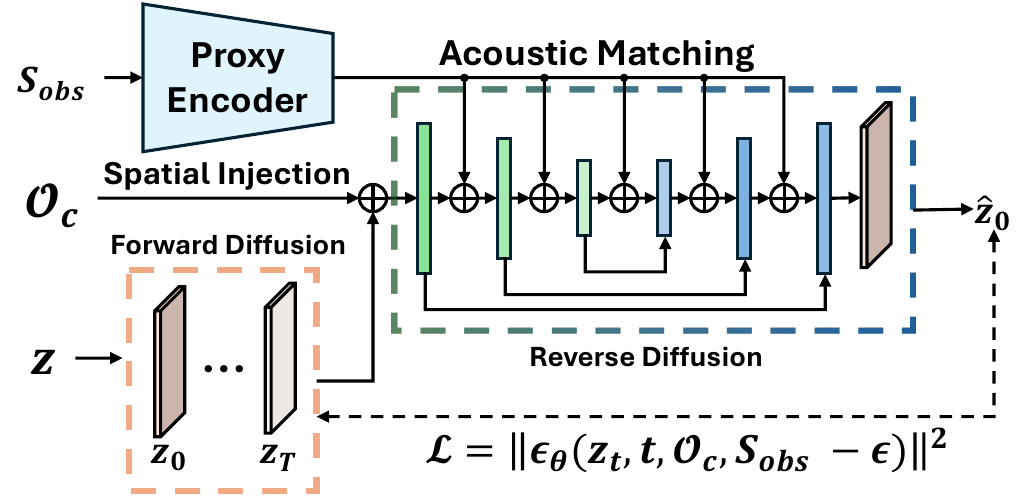}
    \caption{Architecture of PG-LDM}
    \label{fig:pg_ldm}
\end{figure}
\head{Network Architecture}
As in \fig\ref{fig:proxy_frame}, the proxy model maps the
dual-branch channel observations
\(S_{\mathrm{obs}}^{i}=\{S_{\mathrm{co}}^{i},S_{\mathrm{m}}^{i}\}\)
to a device-centric occupancy map \(\mathcal{O}_{c}\).
Here, \(S_{\mathrm{co}}^{i}\) denotes the in-situ channel measured by
the co-located speaker and microphone array, while \(S_{\mathrm{m}}^{i}\)
denotes channels opportunistically estimated from acoustic
transmissions emitted by mobile devices.
A shared encoder employs multi-scale residual blocks to capture propagation
cues over different temporal and frequency scales, and subsequently aggregates
the two branches using transformer layers.
In addition to floorplan reconstruction, auxiliary heads reconstruct the
co-located channel and predict the angle of arrival, source distance,
reflection order, and room type, as in \fig\ref{fig:traj_illu}.
These objectives provide complementary geometric and propagation supervision
for learning a spatially informative representation.
The decoder progressively upsamples the fused representation and injects spatial coordinates at each stage to retain absolute positional information. A dilated refinement module further promotes local geometric continuity before
the prediction head produces the pixel-wise occupancy probabilities.

\subsection{Geometry Prior}
\label{subsec:geometry_prior}
In this section, we model the geometry prior \(p(\Omega)\). It aims to learn topologically valid floorplans, thereby shrinking the search space. However, the space of all possible matrices is vast, hence directly optimizing the geometry \(\Omega\) in the high-dimensional pixel space is intractable and unstable. Our key observation is that the subset of matrices representing valid floor plans lies in a finite set, including the topologically closed, piecewise-linear walls and the symmetry structures. In other words, such a subset forms a low-dimensional manifold embedded within this space.
To explicitly model the geometry prior, we employ a Variational Autoencoder (VAE) to learn a compact latent embedding. Specifically, we learn an encoder \(\mathcal{E}_{g}\) that converts $\Omega_i \in \mathbb{R}^{H\times W}$ to a latent code \(z_i \in \mathbb{R}^{d}\), where $d \ll H \times W$, \ie,
\begin{equation}
q_\phi(\mathbf{z} | \mathbf{\Omega}) = \mathcal{N}(\mathbf{z}; \boldsymbol{\mu}_\phi(\mathbf{\Omega}), \boldsymbol{\sigma}_\phi^2(\mathbf{\Omega})),
\end{equation}
where $\mu_{\phi}(\cdot)$ and \(\sigma_\phi^2(\cdot)\) denotes the mean and variance operator, respectively. Meanwhile, we learn a decoder \(\mathcal{D}_{g}\) that recovers the floorplan from any valid latent codes, \ie,
\begin{equation}
p_\psi(\mathbf{\Omega} | \mathbf{z}) = \mathcal{N}(\mathbf{\Omega}; \mathcal{D}_\psi(\mathbf{z}), \mathbf{I}).
\end{equation}
Effectively, the decoder learns the geometry prior and produces a structurally plausible floorplan.

\begin{figure}[t]
    \centering
        \begin{subfigure}{.45\linewidth}
            \includegraphics[width=.9\linewidth]{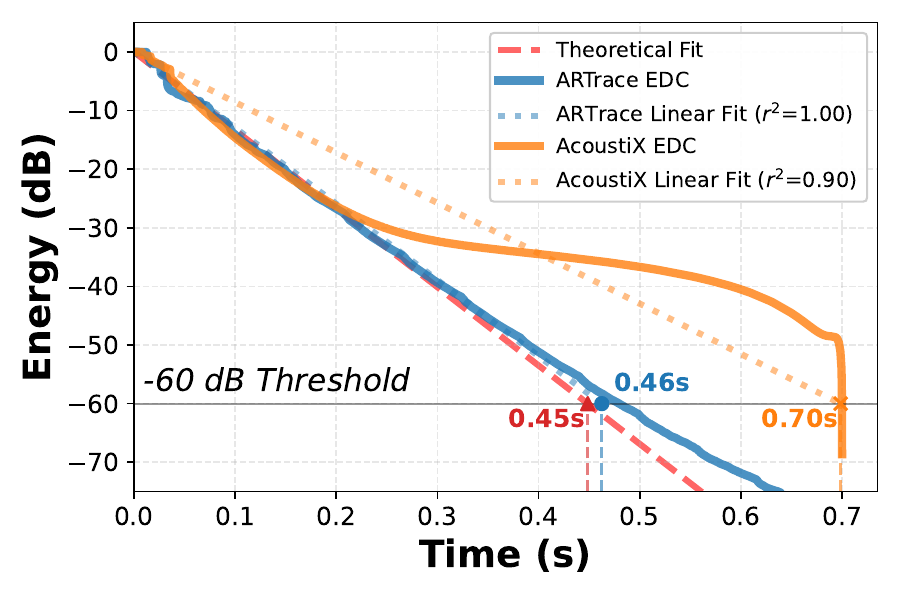}
            \caption{EDC}
            \label{subfig:t60_com}
        \end{subfigure}\hfill
        \begin{subfigure}{.45\linewidth}
            \includegraphics[width=.9\linewidth]{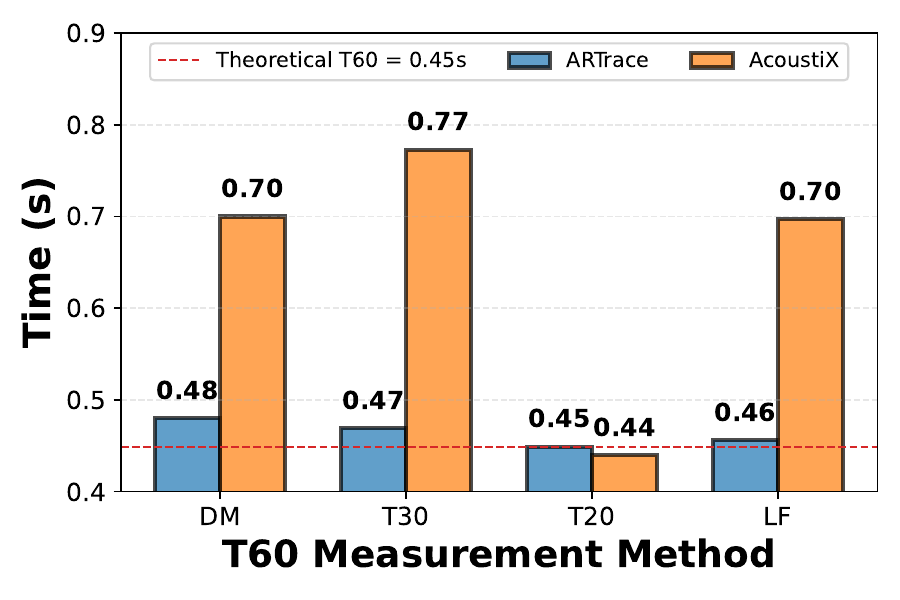}
            \caption{Different Measurements}
            \label{subfig:t60_metric_com}
        \end{subfigure}\hfill
    \caption{Comparisons of acoustic physics simulations}
    \label{fig: rt60}
\end{figure}

\subsection{Conditional Generation}
\label{subsec:pg_ldm}

Recall \eqn\eqref{eq:bayes_decomp}, we formulate the floormap inference task as a conditional generation task. In the previous section, we learn a proxy condition, \ie, an occupancy map $\mathcal{O}_{c}$ and model the geometry prior by casting the geometric features into a latent space $\mathbf{z}$, where $\mathbf{z} = \mathcal{E}_{g}(\Omega)$.
Then the remaining step is to model $p(\mathbf{z}|\mathcal{O}_{c})$, where we leverage the occupancy map $\mathcal{O}_c$ as the spatial condition to infer the latent code $\mathbf{z}$.
To address this, we rewrite $p(\mathbf{z}|\mathcal{O}_{c})$ as $p(\mathbf{z}|\mathcal{O}_{c}, S_{\text{obs}})$ and leverage the conditional diffusion model to represent the distribution.

\begin{figure}[t]
    \centering
    \includegraphics[width=.8\linewidth]{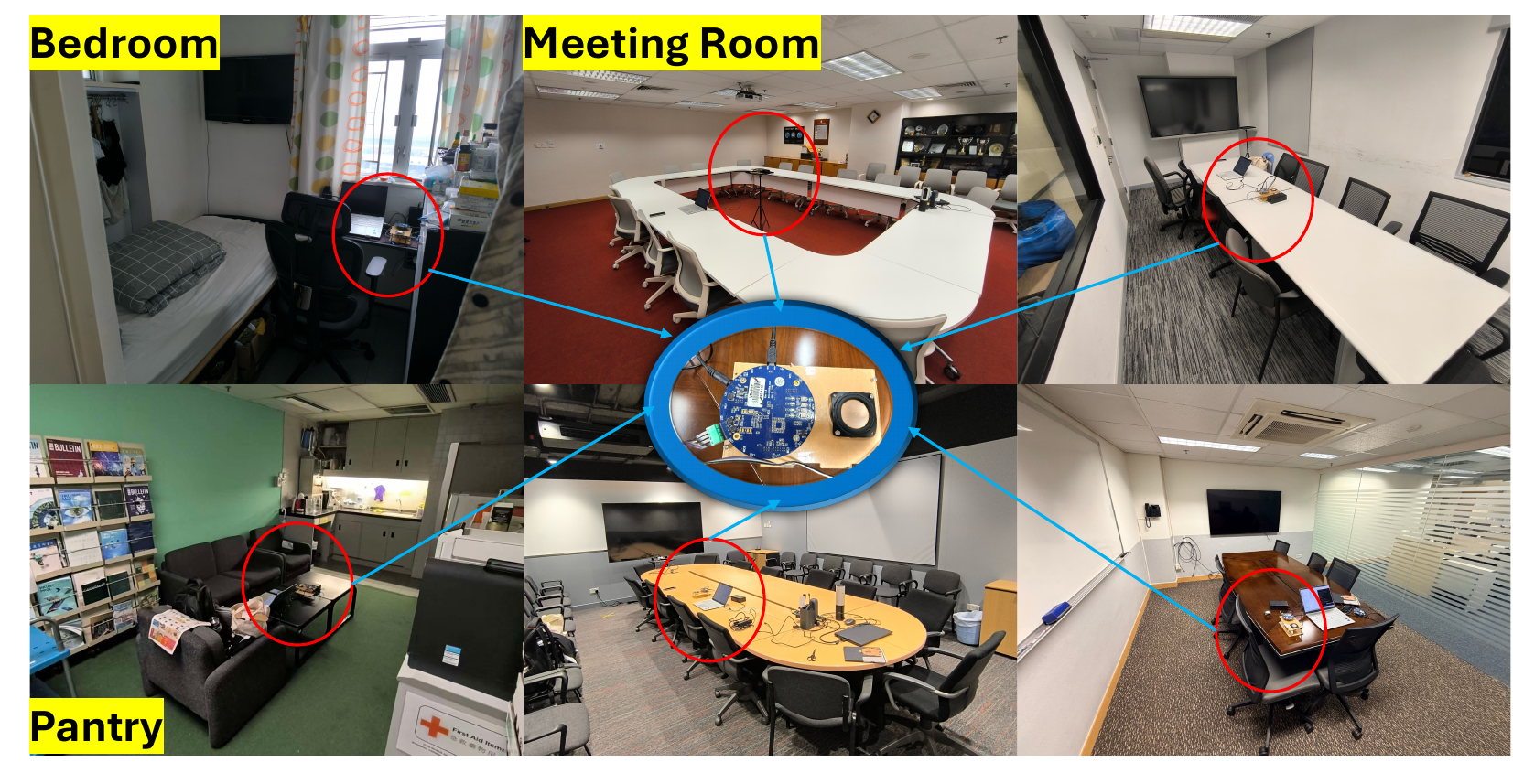}
    \caption{Experiment Settings}
    \label{fig:exp_setting}
\end{figure}

\head{Latent Diffusion Process}
Specifically, we view the original latent \(\mathbf{z}_0\) as the data point, and inject Gaussian noises as

\begin{equation}
    \mathbf{z}_t = \sqrt{\bar{\alpha}_t}\mathbf{z}_0 + \sqrt{1 - \bar{\alpha}_t}\boldsymbol{\epsilon}, \quad \boldsymbol{\epsilon} \sim \mathcal{N}(\mathbf{0}, \mathbf{I}).
\end{equation}
Here $\alpha_t = 1 - \beta_t$ and $\bar{\alpha}_t = \prod_{i=1}^t \alpha_i$, where $\{\beta_t\}_{t=1}^T$ is a variance schedule. Physically, as $t \to T$, the latent code $\mathbf{z}_t$ approaches an isotropic Gaussian distribution, where all structural information of the floorplan is lost.
The goal of reconstruction is to reverse this process: recovering the structured geometry $\mathbf{z}_0$ from noise $\mathbf{z}_T$, guided by $\mathcal{O}_c$ and \(S_{\text{obs}}\), \ie,
\begin{equation}
    p_\theta(\mathbf{z}_{t-1} | \mathbf{z}_t) = \mathcal{N}(\mathbf{z}_{t-1}; \boldsymbol{\mu}_\theta(\mathbf{z}_t, t, \mathcal{O}_c, S_{\text{obs}}), \boldsymbol{\Sigma}_\theta(\mathbf{z}_t, t)).
\end{equation}
Here, the mean $\boldsymbol{\mu}_\theta$ is the core component to be learned. Instead of predicting $\boldsymbol{\mu}_\theta$ directly, we train a neural network $\boldsymbol{\epsilon}_\theta$ to predict the noise $\boldsymbol{\epsilon}$ added in the forward process. The relationship is given by:
\begin{equation}
    \boldsymbol{\mu}_\theta = \frac{1}{\sqrt{\alpha_t}} \left( \mathbf{z}_t - \frac{\beta_t}{\sqrt{1-\bar{\alpha}_t}} \boldsymbol{\epsilon}_\theta(\mathbf{z}_t, t, \mathcal{O}_c, S_{\text{obs}}) \right).
    \label{eq:mu_theta}
\end{equation}

\head{Physics-Guided Optimization} Why does the training of the PG-LDM result in the optimized reconstruction? We analyze this from the score-based generative modeling.
Specifically, the optimization of LDM is equivalent to the optimization of the conditional score function,
\begin{equation}
     s(z_t, \mathcal{O}_c, S_\text{obs}) = \log p_t(z_t|\mathcal{O}_c, S_\text{obs}).
\end{equation}

\begin{lemma}
    The optimization of PG-LDM minimizes an energy potential defined by three competing forces: geometry prior, spatial alignment, and acoustic matching, \ie,
    \begin{equation}
        \boldsymbol{\epsilon}_\theta^* \propto \nabla_{z_t}(\log p_t(z_t) + \log p_t(\mathcal{O}_c|z_t) + \log p_t(S_\text{obs}|z_t))
    \end{equation}
\end{lemma}

We leave the proof to \autoref{app:lemma3_proof}. Therefore, the PG-LDM reconstructs the floorplan by converging toward a state that simultaneously satisfies learned spatial priors, semantic alignment, and physical acoustic consistency.
\begin{figure*}[t]
    \centering
    \includegraphics[width=.85\linewidth]{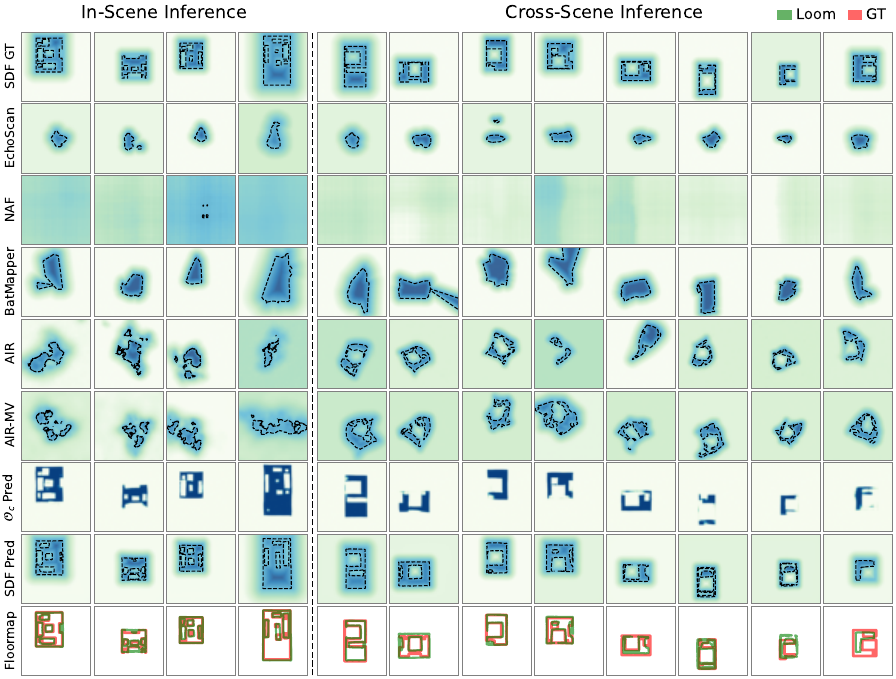}
    \caption{Visualizations of Inferring Furnished Room.}
    \label{fig:illu_3dfront}
\end{figure*}

\head{Network Design} As shown in \fig\ref{fig:pg_ldm}, we implement the model with a dual-pathway architecture. Since $\mathcal{O}_c$ represents the spatial gradient field, we inject \(\mathcal{O}_c\) via concatenation at the input level. At the same time, we model $\nabla \log p(S_{\text{obs}} | \mathbf{z}_t)$ via semantic modulation. We inject the global acoustic scene as a semantic condition, and the network learns to match the structure generated with the priors. We employ a U-Net backbone to integrate these forces and predict the noise $\boldsymbol{\epsilon}$.
We optimize the PG-LDM using MSE loss between the predicted noise and the ground truth noise.

\subsection{Multi-Session Score Composition}
\label{subsec:poe}
In daily deployments, a stationary speaker accumulates interactions continuously over hours or days.
Naively feeding all sessions into a single proxy forward pass shifts the input cardinality outside the training distribution, distorting pooled embeddings and causing accuracy to saturate or drop.

To scale seamlessly without retraining, \sysname partitions accumulated observations into $K$ subsets $\{S_{\text{obs}}^{(k)}\}_{k=1}^{K}$ and passes each through the proxy network to obtain a spatial condition $\mathcal{O}_c^{(k)}$. We then fuse these subset posteriors via Product-of-Experts (PoE), which takes their geometric mean so that only floorplans consistent with all subsets retain high probability. Because taking the score of a
product of densities turns multiplication into addition, reverse diffusion simply averages the conditional noise predictions at each denoising step $t$:
\begin{equation}
    \tilde{\boldsymbol{\epsilon}}_\theta(\mathbf{z}_t, t) = \frac{1}{K} \sum_{k=1}^{K} \boldsymbol{\epsilon}_\theta(\mathbf{z}_t, t, \mathcal{O}_c^{(k)},
    S_{\text{obs}}^{(k)}).
\end{equation}
Composing inside latent denoising rather than averaging final predictions lets every subset add geometric constraints while PG-LDM prior enforces a valid floorplan.

\section{Implementation}

\subsection{Implementation Details}
\label{sec:impl}
We list our training details and parameters in \autoref{app:train_detail}.

\head{Acoustic Data Collection}
We use COTS devices \cite{minidsp, Speakers} for real-world measurements.
Beyond standard logarithmic sweeps \cite{Farina2000SimultaneousMO}, our acoustic collection incorporates diverse everyday sound sources including human speech from LibriSpeech \cite{panayotov2015librispeech}, music tracks \cite{defferrard2017fma}, and non-verbal vocalizations and household sounds from ESC-50 \cite{piczak2015esc}, paired with measured device background noise.
The user continuously moves around and plays the sound using the mobile phone. We sample 10 consecutive points for each trajectory path, which consumes less than 1 minute. We do not limit the paths of the users. Notably, our data collection is significantly less burdensome than prior active scanning methods.

\head{Floorplan Data Preprocessing} We leverage the 3D-FRONT dataset \cite{fu20213d} to represent complex, furnished real-world environments, benefiting from its rich semantic annotations and diverse room types. At the same time, we collect real-world indoor scenes as shown in \fig\ref{fig:exp_setting}. We capture point clouds using Polycam \cite{chen2025invertwin}, process them in Blender, and export them into the Mitsuba XML format \cite{nimier2019mitsuba} for learning.

\begin{figure*}[t]
    \centering
    \includegraphics[width=0.9\linewidth]{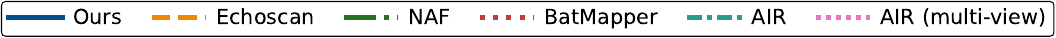}
    \par\vspace{2pt}
    \begin{minipage}[t]{0.49\linewidth}
        \centering
        \begin{subfigure}[t]{0.33\linewidth}
            \centering
            \includegraphics[width=\linewidth]{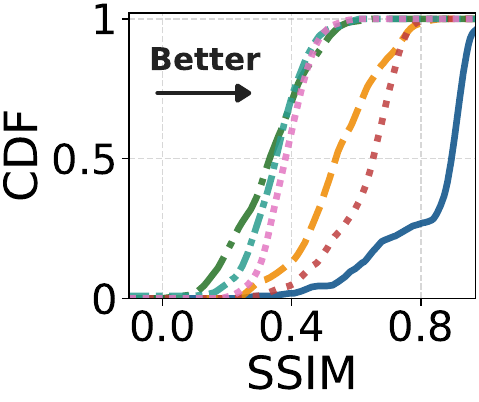}
            \caption{SSIM}
            \label{subfig:in_ssim}
        \end{subfigure}\hfill
        \begin{subfigure}[t]{0.33\linewidth}
            \centering
            \includegraphics[width=\linewidth]{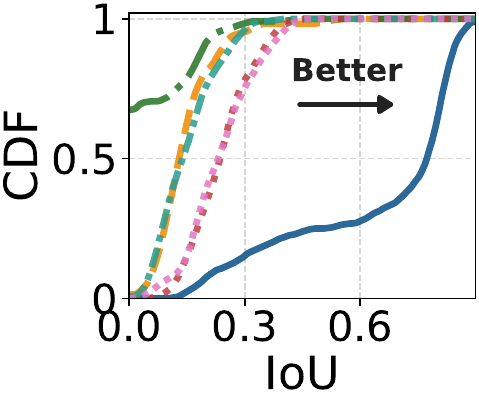}
            \caption{IoU}
            \label{subfig:in_iou}
        \end{subfigure}\hfill
        \begin{subfigure}[t]{0.33\linewidth}
            \centering
            \includegraphics[width=\linewidth]{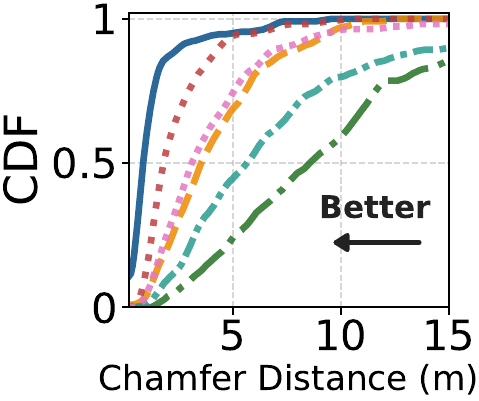}
            \caption{Chamfer}
            \label{subfig:in_chamfer}
        \end{subfigure}
        \caption{In-Scene Performances}
        \label{fig:in_scene}
    \end{minipage}\hfill
    \begin{minipage}[t]{0.49\linewidth}
        \centering
        \begin{subfigure}[t]{0.33\linewidth}
            \centering
            \includegraphics[width=\linewidth]{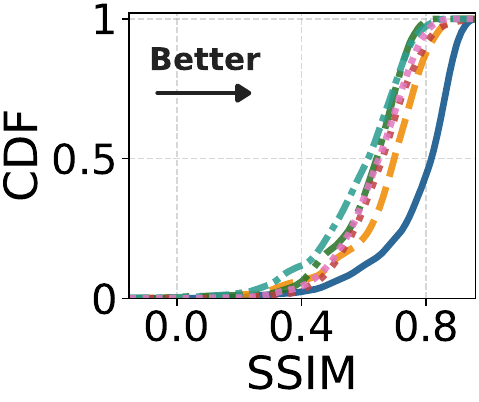}
            \caption{SSIM}
            \label{subfig:cross_ssim}
        \end{subfigure}\hfill
        \begin{subfigure}[t]{0.33\linewidth}
            \centering
            \includegraphics[width=\linewidth]{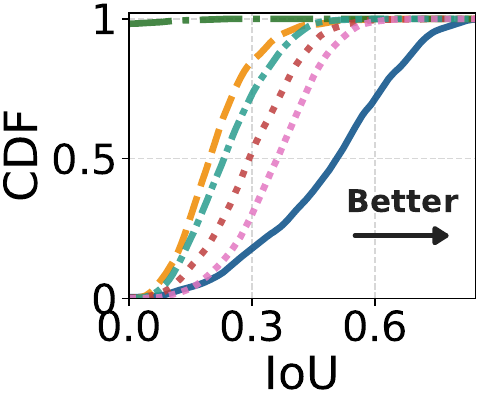}
            \caption{IoU}
            \label{subfig:cross_iou}
        \end{subfigure}\hfill
        \begin{subfigure}[t]{0.33\linewidth}
            \centering
            \includegraphics[width=\linewidth]{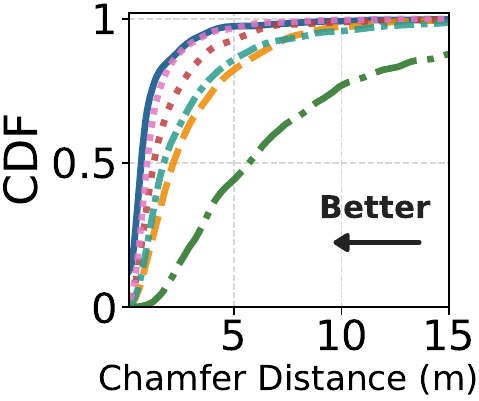}
            \caption{Chamfer}
            \label{subfig:cross_chamfer}
        \end{subfigure}
        \caption{Cross-Scene Performances}
        \label{fig:cross_scene}
    \end{minipage}
\end{figure*}
\begin{figure}[t]
    \centering
    \includegraphics[width=.85\linewidth]{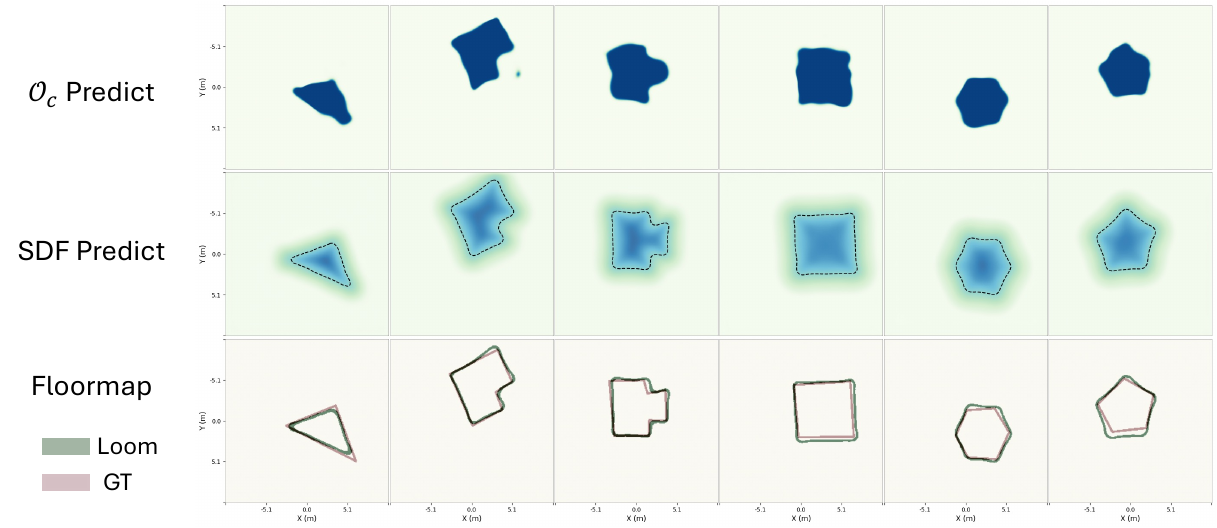}
    \caption{Visualizations of Inferring Empty Rooms}
    \label{fig:illu_simu}
\end{figure}

\subsection{Data Engine}
Training neural floorplan models requires large-scale, physically accurate paired acoustic data. Existing simulators either lack differentiability and custom scene support \cite{scheibler2018pyroomacoustics, savva2019habitat} or rely on electromagnetic heuristics \cite{hoydis2023sionna, lan2024acoustic} such as post-hoc frequency kernels and random phase perturbations. As shown in \fig\ref{fig: rt60}, these heuristics warp the Energy Decay Curve (EDC) and overestimate reverberation time (T60) in AcoustiX. We therefore build \enginename\footnote{Available at \url{https://github.com/aiot-lab/ArTrace}.}, an acoustic-specific differentiable ray tracer on OptiX \cite{parker2010optix} and DrJit \cite{jakob2022dr} detailed in \autoref{app:data_engine}, which closely matches theoretical thermodynamic EDC trajectories and standardized T60 metrics.

\head{Differentiable Sim-to-Real Optimization}
Beyond generating large-scale training data, \sysname actively leverages the differentiability of \enginename to close the acoustic gap between simulation and commodity hardware. Rather than assuming uniform wideband room absorption, we group scene surfaces into six semantic material classes and simulate six octave frequency bands from 250\,Hz to 8\,kHz. Using gradient-based optimization through \enginename, we jointly calibrate per-class absorption and scattering distributions alongside shared device parameters including per-band speaker and microphone gain, noise floor, and onset offset against real recordings. Detailed results are reflected in \autoref{app:data_engine}.

\subsection{Online Adaptation}
\label{subsec:online_adaption}
In real homes, observed RIRs reflect not only room geometry but also hardware drift, frequency coloration, ambient noise, and diverse surface materials, yet an unseen room provides no reference floorplan for supervised tuning.
Our key insight is that while early-reflection timing and direction encode room geometry, macroscopic energy decay primarily reflects surface absorption.
To this end, \sysname causally estimates the room's decay rate from daily interactions. Rather than reconstructing the exact RIR from decay alone, it uses our calibrated measurement model to modulate the reverberation envelope of diverse training RIRs, while preserving their underlying geometric multipath structure. We then distill the proxy encoder against a frozen teacher with the PG-LDM geometry prior fixed to prevent geometric drift, and fuse multi-day observations via PoE score composition in \S\ref{subsec:poe}.
\begin{figure}[t]
    \centering
    \begin{minipage}{0.45\linewidth}
        \centering
        \includegraphics[width=\linewidth]{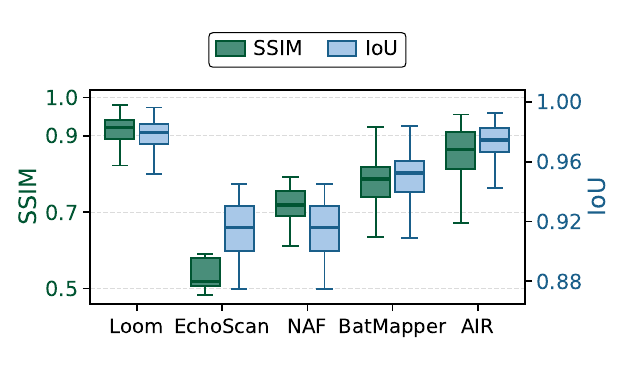}
        \caption{Empty Rooms}
        \label{subfig:empty_rooms}
    \end{minipage}\hfill
    \begin{minipage}{0.54\linewidth}
        \centering
        \includegraphics[width=\linewidth]{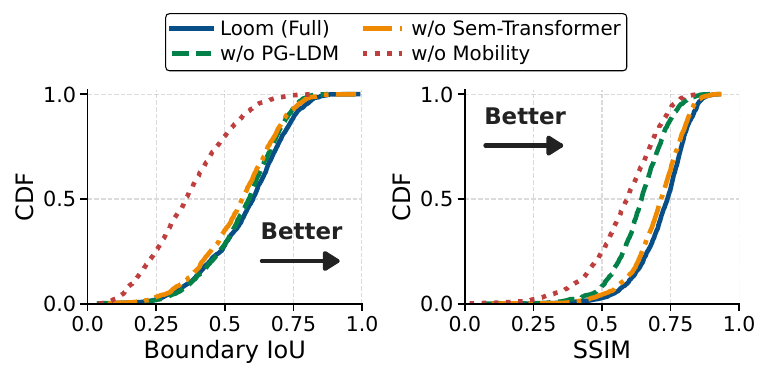}
        \caption{Ablation Result}
        \label{subfig:proxy_only}
    \end{minipage}\hfill
\end{figure}

\begin{figure*}[t]
    \begin{minipage}{0.24\linewidth}
        \centering
        \includegraphics[width=\linewidth]{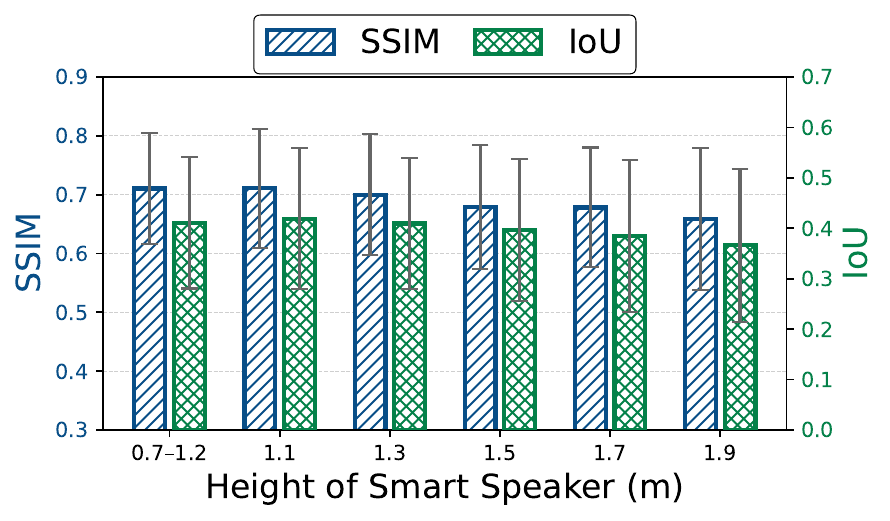}
        \caption{Speaker Heights}
        \label{fig:diff_speaker_height}
    \end{minipage}\hfill
    \begin{minipage}{0.24\linewidth}
        \centering
        \includegraphics[width=\linewidth]{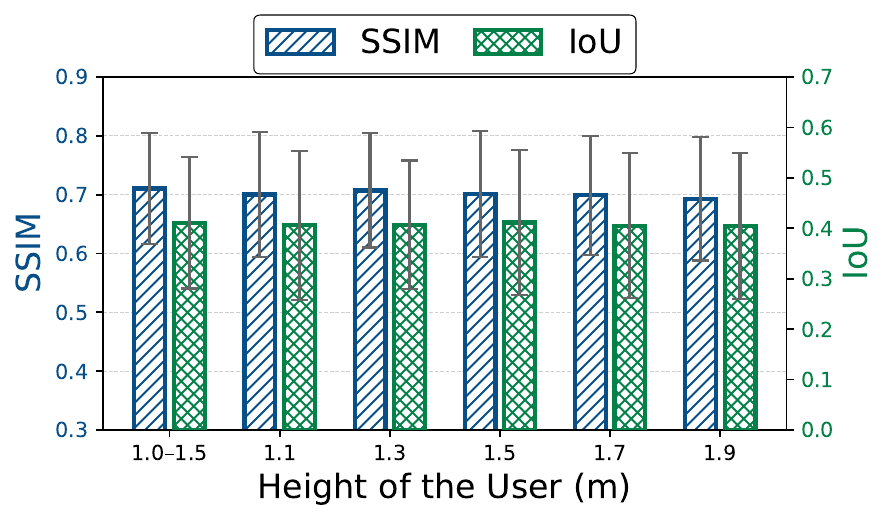}
        \caption{User Heights}
        \label{diff_user_height}
    \end{minipage}\hfill
    \begin{minipage}{0.24\linewidth}
        \centering
        \includegraphics[width=\linewidth]{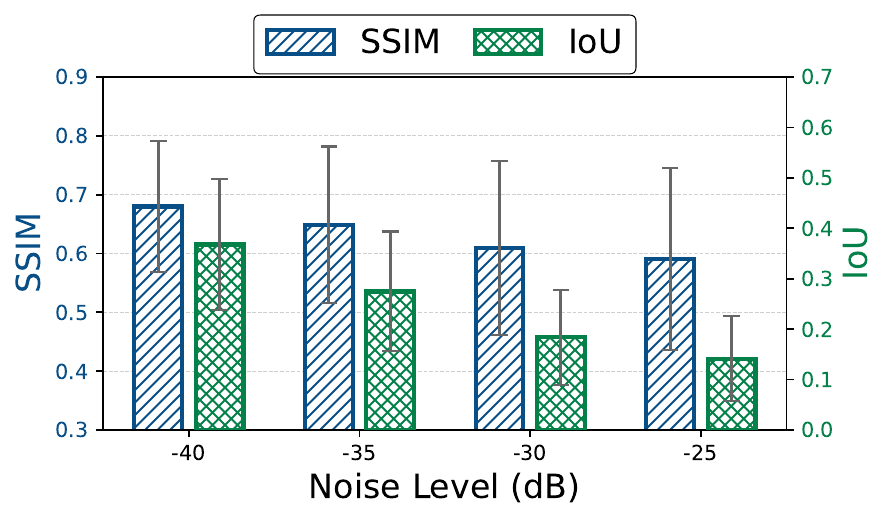}
        \caption{Different Noises}
        \label{fig:diff_noise}
    \end{minipage}\hfill
    \begin{minipage}{0.24\linewidth}
        \centering
        \includegraphics[width=\linewidth]{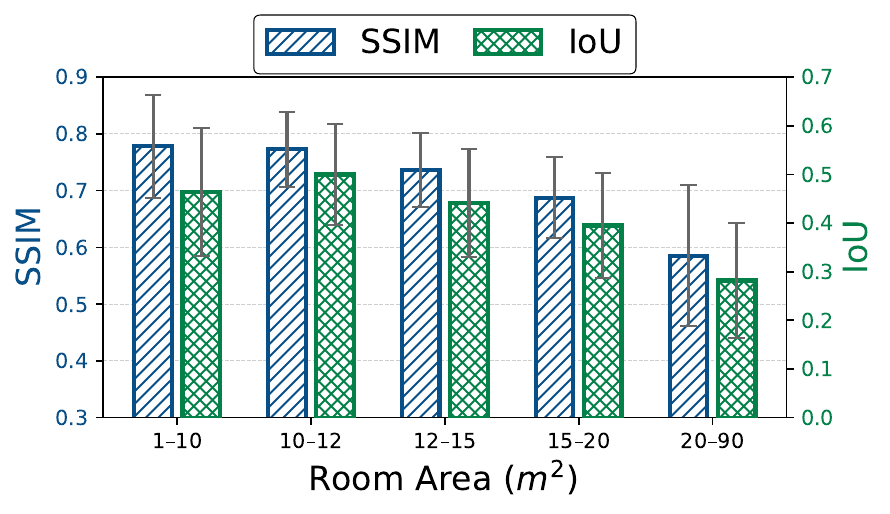}
        \caption{Different Areas}
        \label{fig:diff_area}
    \end{minipage}
\end{figure*}
\begin{figure*}[t]
    \centering
    \begin{minipage}[t]{0.49\linewidth}
    \centering
    \begin{subfigure}[t]{0.49\linewidth}
        \centering
        \includegraphics[width=\linewidth]{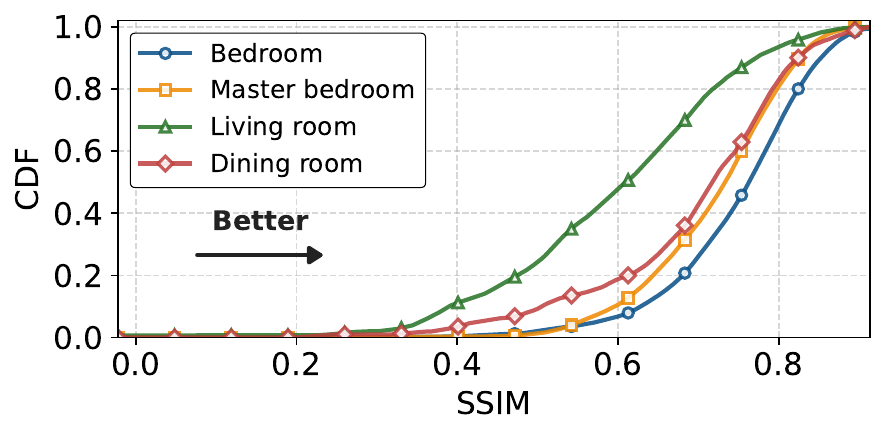}
        \caption{SSIM}
        \label{subfig:shape_ssim}
    \end{subfigure}\hfill
    \begin{subfigure}[t]{0.49\linewidth}
        \centering
        \includegraphics[width=\linewidth]{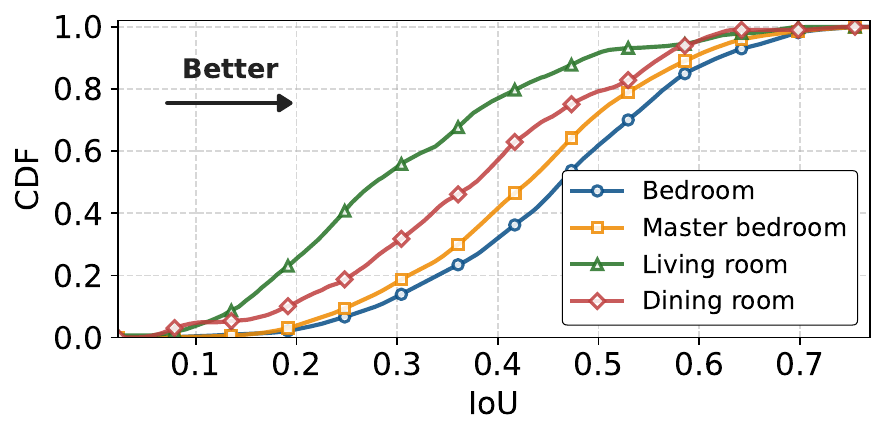}
        \caption{IoU}
        \label{subfig:shape_iou}
    \end{subfigure}
    \caption{Different Room Types}
    \label{fig:diff_shape}
    \end{minipage}
    \hfill
    \begin{minipage}[t]{0.49\linewidth}
    \centering
    \begin{subfigure}[t]{0.49\linewidth}
        \centering
    \includegraphics[width=\linewidth]{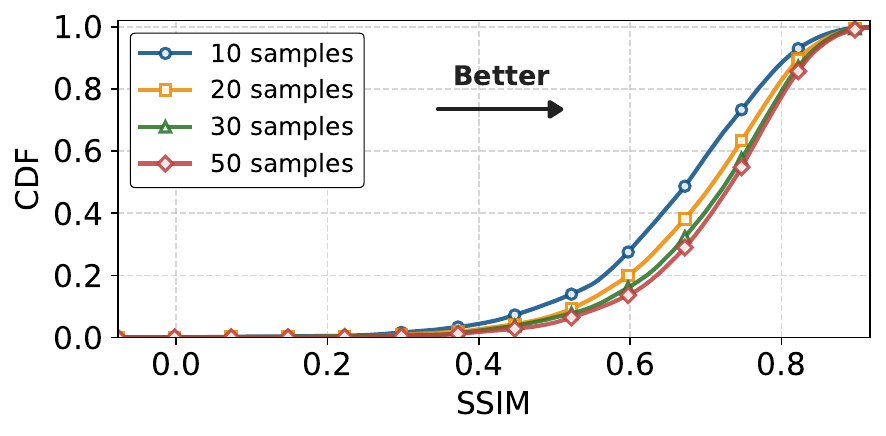}
        \caption{SSIM}
        \label{subfig:traj_ssim}
    \end{subfigure}\hfill
    \begin{subfigure}[t]{0.49\linewidth}
        \centering
        \includegraphics[width=\linewidth]{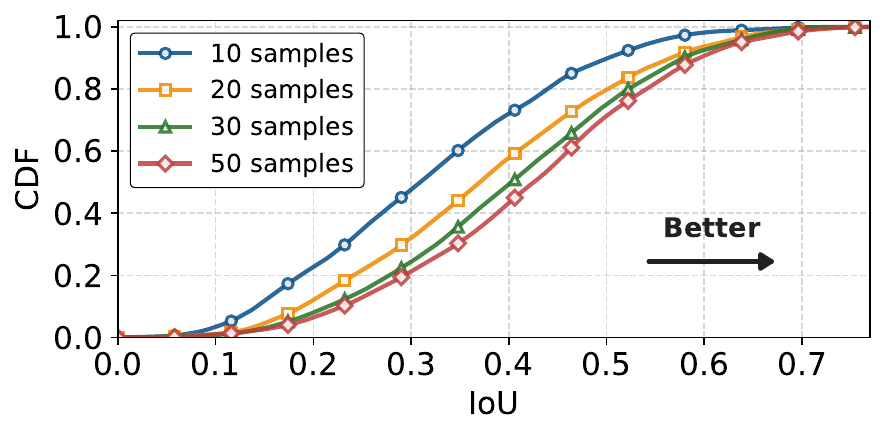}
        \caption{IoU}
        \label{subfig:traj_iou}
    \end{subfigure}
    \caption{Different Number of Samples}
    \label{fig:diff_trajnum}
    \end{minipage}
\end{figure*}

\section{Evaluation}
\label{sec:eval}

\subsection{Comparative Study}

\head{Metrics}
We evaluate all methods across in-scene, cross-scene, and real-world settings using three complementary metrics on the predicted SDF. We report SSIM to measure global structural fidelity, Boundary IoU to measure overlap along the narrow wall band around the zero level-set of the SDF, and Chamfer Distance in square meters to measure geometric contour error where lower values are better.

\head{Baseline}
We compare \sysname against five representative baselines. EchoScan \cite{yeon2024echoscan} is a supervised regression-based method. NAF \cite{luo2022learning} is a neural acoustic field framework for an implicit per-scene representation. BatMapper \cite{zhou2017batmapper} is a non-learning geometric floorplan reconstruction baseline. AIR \cite{hao2026acoustic} is an acoustic inverse rendering method that projects beamformed circular-array responses into bird's-eye-view features. AIR-MV extends AIR to aggregate the multi-view mobile trajectory observations for fair comparison.

\head{Performances of Furnished Rooms}
\fig\ref{fig:illu_3dfront} visually compares reconstructions in furnished 3D-FRONT rooms. \sysname recovers coherent proxy maps $\mathcal{O}_c$ and sharp floorplan boundaries, whereas baselines produce blurred maps or lose structural outlines under furniture clutter. Quantitatively in \fig\ref{fig:in_scene}, \sysname reaches 0.826 SSIM, 0.650 Boundary IoU, and 1.25\,m$^2$ Chamfer Distance in the in-scene setting. Compared with the strongest baseline BatMapper, \sysname improves SSIM by 33.4\%, delivers 2.77$\times$ higher Boundary IoU, and lowers Chamfer error by 46.0\%, while reducing geometric error by 87.1\% relative to NAF. In the cross-scene setting in \fig\ref{fig:cross_scene}, \sysname generalizes reliably to unseen room categories with 0.770 SSIM, 0.482 Boundary IoU, and 1.17\,m$^2$ Chamfer Distance, outperforming the strongest cross-scene baseline AIR-MV by 36.1\% in Boundary IoU and 22.4\% in SSIM. These gains reflect a clear structural advantage. Pure echo triangulation breaks down when furniture fragments early reflections, and direct neural regression overfits scene-specific cues, whereas our physics-guided latent prior separates room boundaries from clutter and transfers cleanly across unseen layouts.

\head{Performances of Empty Rooms}
We further evaluate \sysname on synthetic empty rooms with diverse polygon shapes in \fig\ref{fig:illu_simu} and \fig\ref{subfig:empty_rooms}. \sysname accurately recovers non-rectangular corners and concave walls, achieving 0.906 SSIM, 0.975 IoU, and 2.21\,m$^2$ Chamfer Distance. It outperforms all four baselines, lowering Chamfer error by 29.3\% over BatMapper and 77.6\% over NAF, showing that multi-view acoustic parallax paired with a learned geometric manifold resolves complex topologies even without furniture cues.

\head{Ablation Study}
 As shown in \fig\ref{subfig:proxy_only}, full \sysname achieves 0.580 Boundary IoU, 0.721 SSIM, and 1.09\,m$^2$ Chamfer Distance. Removing user mobility causes the sharpest collapse, cutting Boundary IoU by 37.3\% and increasing Chamfer error by 2.39$\times$, which confirms that passive interactions is the primary source of spatial observability. Removing the PG-LDM worsens Chamfer error by 18.5\%, validating that diffusion sharpens blurred regression boundaries into valid layouts. Removing the semantic transformer drops Boundary IoU by 5.3\% and raises Chamfer error by 10.2\%, highlighting the value of cross-view semantic fusion.

\subsection{MicroBenchmarks}

\head{Different Smart Speaker Heights}
As shown in \fig\ref{fig:diff_speaker_height}, within typical tabletop placements of 1.1 to 1.3\,m, performance stays nearly flat with less than 0.01 variation. Raising the speaker near ceiling height at 1.9\,m introduces only a modest 10.9\% relative decline in Boundary IoU as floor and ceiling reflection delays shift outside the training range, demonstrating practical placement robustness.
\begin{figure*}[t]
    \centering
    \captionsetup{justification=centering}
    \begin{minipage}[b]{0.28\linewidth}
        \centering
        \includegraphics[width=\linewidth]{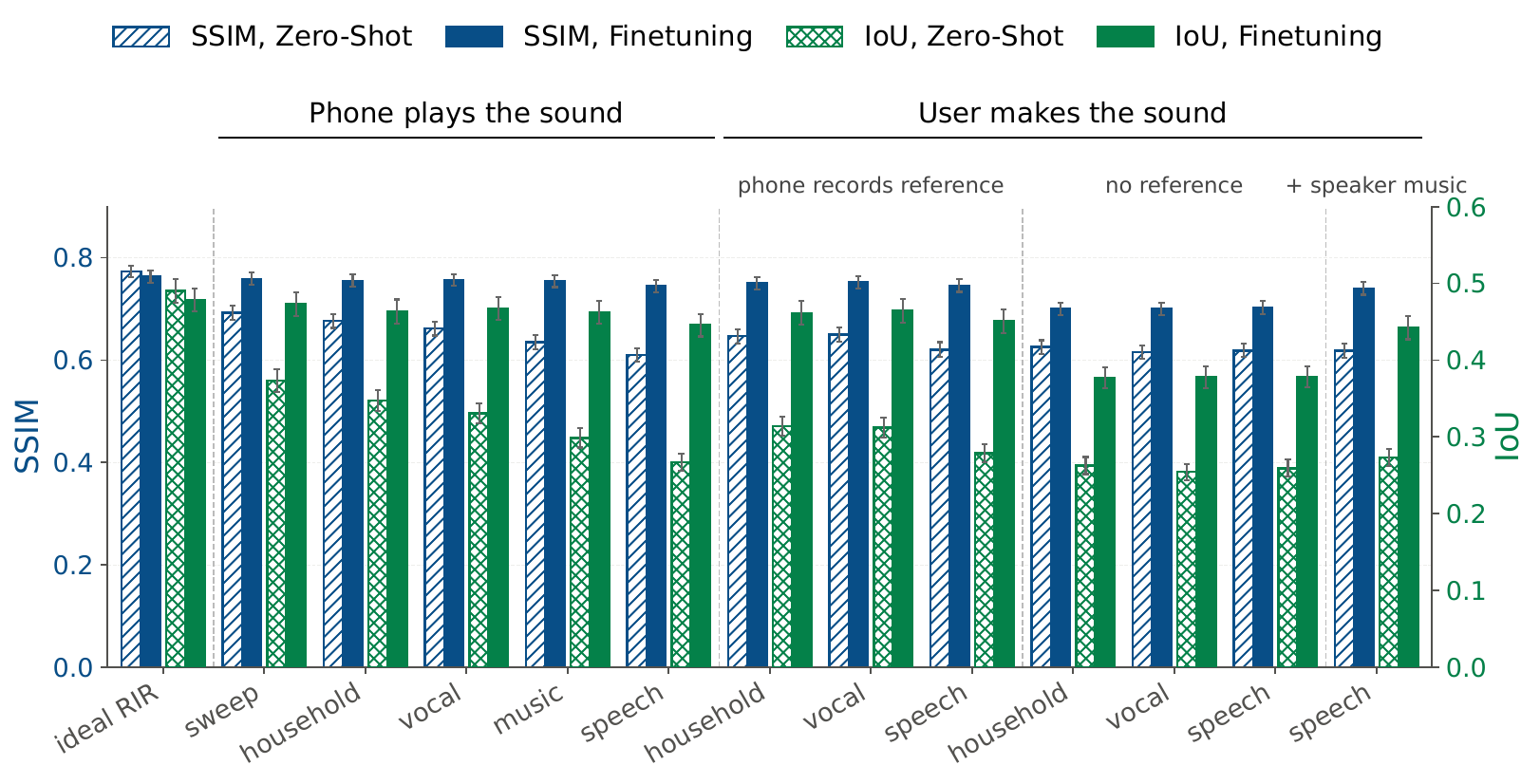}
        \caption{Sound Sources}
        \label{fig:sound_source}
    \end{minipage}\hfill
    \begin{minipage}[b]{0.28\linewidth}
        \centering
        \includegraphics[width=\linewidth]{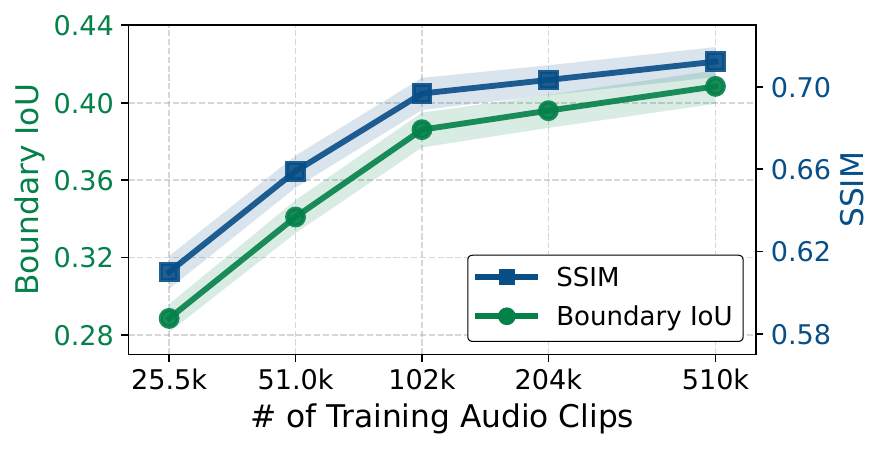}
        \caption{Data Scaling}
        \label{fig:scaling}
    \end{minipage}\hfill
    \begin{minipage}[b]{0.42\linewidth}
        \centering
        \includegraphics[width=\linewidth]{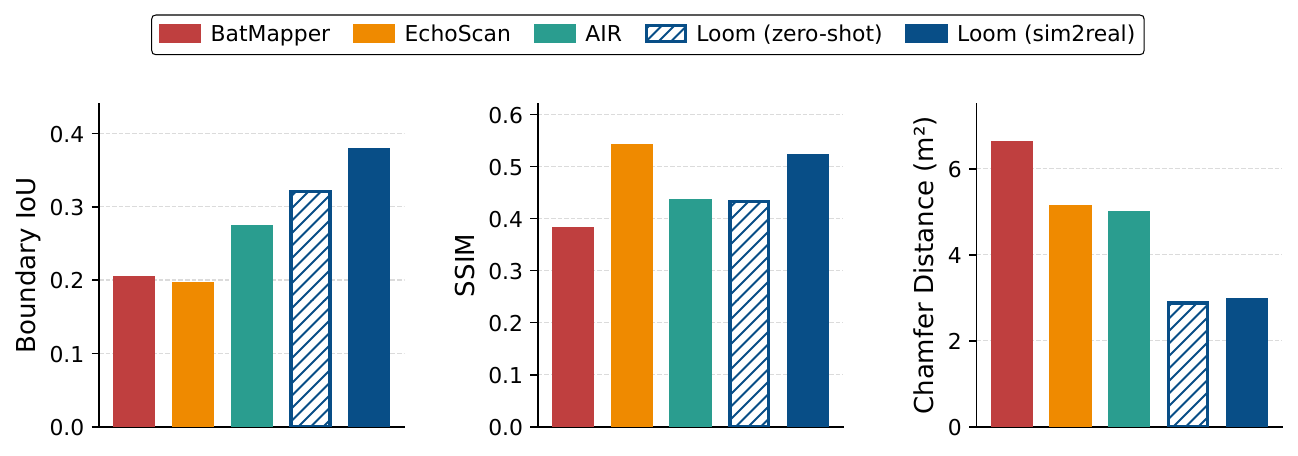}
        \caption{In-the-Wild Performances}
        \label{fig:real_world_performance}
    \end{minipage}
\end{figure*}
\begin{figure}[t]
    \centering
    \includegraphics[width=\linewidth]{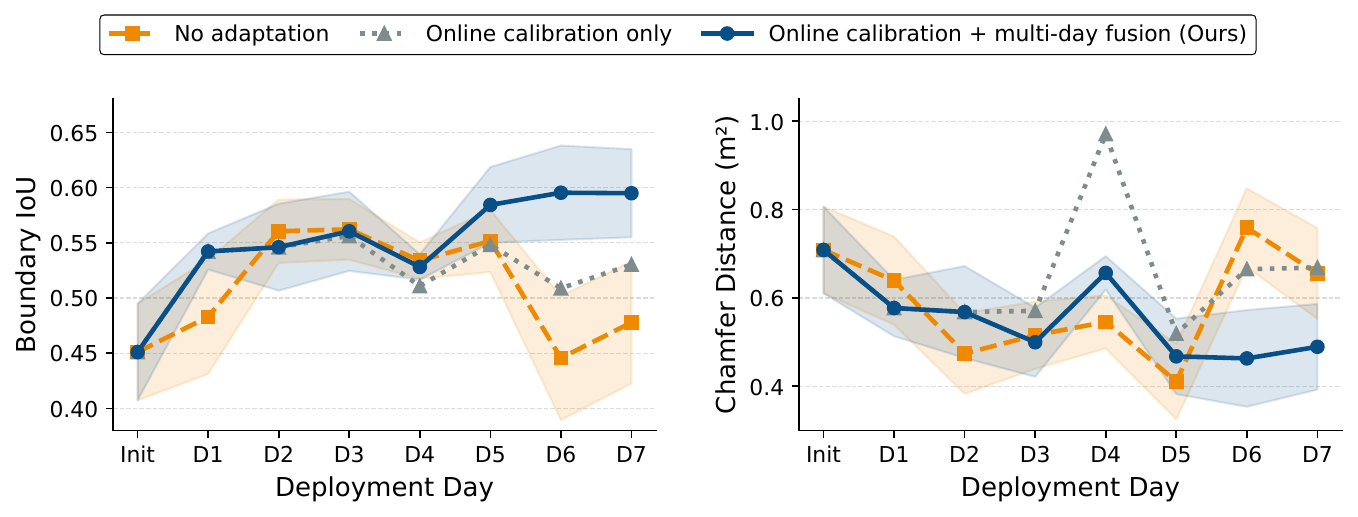}
    \caption{One-Week Iterative Study}
    \label{fig:one_week_study}
\end{figure}

\head{Different User Heights}
As in \fig\ref{diff_user_height}, \sysname exhibits virtually complete height invariance. Boundary IoU varies by less than 0.006 across 1.1 to 1.9\,m and SSIM remains steady near 0.70, because horizontal wall reflections dominate our egocentric representation regardless of user stature.

\head{Different Noises}
As shown in \fig\ref{fig:diff_noise}, \sysname retains 95.5\% of its clean SSIM at $-40$\,dB noise. Under heavier noise, accuracy degrades smoothly rather than collapsing, reflecting that elevated noise floors gradually mask weak high-order echoes while coarse layout cues remain recoverable.

\head{Different Room Areas}
In \fig\ref{fig:diff_area}, \sysname achieves its highest precision in typical residential rooms, reaching 0.778 SSIM and 0.500 Boundary IoU, and remains reliable up to 20\,m$^2$. Very large open spaces above 20\,m$^2$ exhibit lower boundary accuracy because spherical spreading weakens distant wall echoes and open layouts carry higher geometric ambiguity.

\head{Different Room Types}
\fig\ref{fig:diff_shape} compares performance across residential room categories. Enclosed layouts such as bedrooms and master bedrooms achieve the highest fidelity at 0.745 and 0.717 SSIM, followed by dining rooms, while open-plan living rooms are the most challenging at 0.592 SSIM. Stronger enclosure produces denser early reflections, allowing a unified model to constrain boundaries tightly.

\head{Different Number of Mobile Samples}
As shown in \fig\ref{fig:diff_trajnum}, increasing mobile observations from 10 to 50 samples monotonically raises Boundary IoU by 32.5\% and lowers Chamfer error by 39.3\%. Importantly, just 20 to 30 samples already capture over 83\% of the total gain, showing that \sysname converges rapidly from sparse daily interactions.

\head{Different Sound Sources}
\fig\ref{fig:sound_source} evaluates \sysname under everyday audio excitations. Training with multi-source acoustic collection restores nearly full ideal accuracy across known playback, companion-reference, and passive speech plus music. Even under the hardest blind user-emitted speech and vocalizations with no reference signal, multi-source training lifts SSIM by 14.7\%, and cuts Chamfer error by 33.9\%, confirming that \sysname can opportunistically harvest everyday domestic sounds rather than relying on active sweeps.

\head{Data Scaling}
To examine how \sysname scales with training data, \fig\ref{fig:scaling} increases the number of training audio clips by 20$\times$ from 25.5k to 510k. Reconstruction quality improves continuously as more data are added, cutting Chamfer error by 38.9\% to 1.10\,m$^2$. Notably, both curves retain a clear upward slope even at 510k clips without showing saturation, indicating that \sysname has strong headroom to improve further with even larger acoustic corpora.

\head{Latency} We benchmark the latency of \sysname. The proxy encoder achieves an average latency of 5.9ms per input $S_{\text{obs}}$, while the proxy decoder takes 7.43ms. For the PG-LDM, the end-to-end latency is larger, reaching 439.79ms. Nevertheless, since \sysname achieves passive convergence through iterative user interactions, this latency remains acceptable in practice.

\subsection{\sysname in the Wild}
To verify real-world practicality, we evaluate \sysname across real indoor rooms and a one-week residential deployment.

\head{In-the-Wild Performance}
\fig\ref{fig:real_world_performance} benchmarks \sysname against BatMapper, EchoScan, and AIR across real indoor rooms without any target-room layout supervision. Even in a zero-shot setting without calibration, \sysname outperforms AIR and BatMapper on wall localization and reduces Chamfer error by 42.3\% relative to AIR. Adding our differentiable acoustic sim-to-real calibration further improves Boundary IoU by 17.8\% to 0.378 and SSIM by 20.5\% to 0.522, surpassing the strongest baseline AIR by 38.7\% in Boundary IoU with 40.6\% lower Chamfer error. Although EchoScan shows higher raw SSIM from overly smooth grayscale predictions, its wall localization fails sharply with nearly half the Boundary IoU of \sysname. These results confirm that calibrating simulated material and device acoustics effectively bridges the hardware domain gap without target-room geometry labels.
\begin{figure}[t]
    \centering
    \begin{subfigure}{0.46\linewidth}
        \centering
        \includegraphics[width=0.9\linewidth]{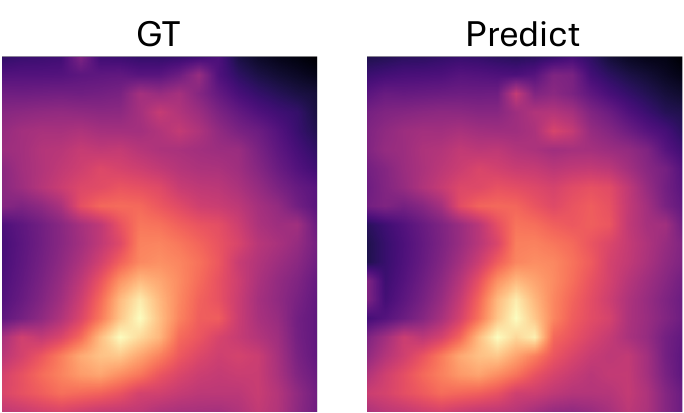}
        \caption{Furnished Room}
    \end{subfigure}\hfill
    \begin{subfigure}{0.48\linewidth}
        \centering
        \includegraphics[width=0.9\linewidth]{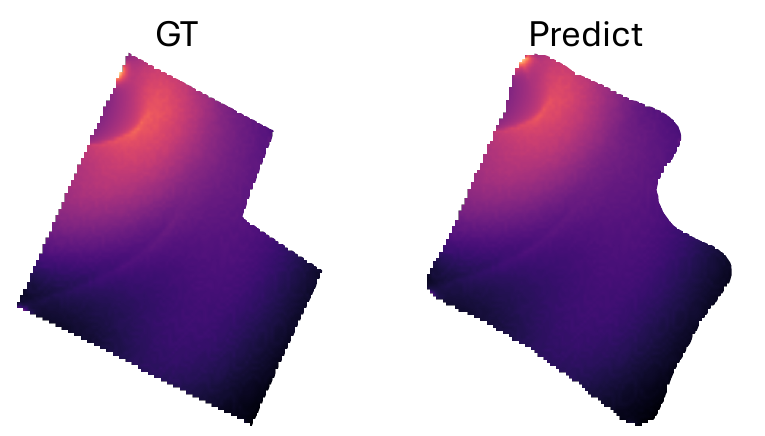}
        \caption{Empty Room}
    \end{subfigure}
    \caption{Spatial Distribution of the Acoustic Field}
    \label{fig:sound_field_res}
\end{figure}
\head{One-Week Longitudinal Study}
To evaluate long-term stability without layout ground truth, we deploy \sysname for seven days in an unseen home as passive interactions accumulate over time. Following \S\ref{subsec:online_adaption} and \S\ref{subsec:poe}, \sysname causally tracks the room reverberation decay each day, adapts the proxy encoder on decay-matched acoustics with a frozen geometry prior, and fuses multi-day subsets via PoE composition. As shown in \fig\ref{fig:one_week_study}, from initial deployment to Day 7, \sysname improves Boundary IoU by 31.9\% from 0.451 to 0.595 and reduces Chamfer Distance by 31.0\% to 0.489\,m$^2$. By contrast, naively pooling multi-day sessions into a frozen model degrades after Day 5 due to input-cardinality shift, finishing 24.5\% lower than our full method on Day 7, while online calibration without PoE plateaus 12.3\% lower. This confirms that reverberation-matched calibration and in-distribution PoE fusion are complementary and jointly necessary for continual refinement. Residual discrepancies stem from two practical factors. First, real living spaces are not strictly static, as everyday movement of chairs and bedding alters local reflections. Second, ambient noise in uncurated sessions adds variance to blind decay estimation. Overall, \sysname operates reliably and refines floorplans progressively in real homes without layout annotations.

\section{Related Work}

\head{Modeling the Signal Field} Existing approaches generally fall into four categories, each with distinct limitations.
\A \head{Neural Field Rendering} Since NeRF \cite{mildenhall2021nerf}, numerous works have attempted to model wireless \cite{zhao2023nerf2, lu2024newrf, amballa2025can, liu2025rasterizing, yang2025gwrf} or acoustic environments \cite{luo2022learning, lan2024acoustic, si2025explicit} via neural field rendering. These methods represent the environment as a continuous function, mapping coordinates to signal observations.
However, the geometry is entangled within the network parameters, failing to output interpretable floorplans.
Furthermore, these methods are inherently scene-specific, and require dense, active sampling to fit a single room with precise global coordinates.
\B \head{Differentiable Ray Tracing (DRT)} DRT methods \cite{orekondy2023winert, hoydis2023sionna, han2025rayloc, chen2025invertwin, jin2024diffsound, juterbock2025misuka, lan2024acoustic} integrate the physics of wave propagation directly into the optimization loop.
However, these methods effectively solve a parameter refinement problem rather than a topology discovery problem. They excel at fine-tuning the material properties \cite{hoydis2023sionna, han2025rayloc, jin2024diffsound, lan2024acoustic} or exact positions of known walls \cite{juterbock2025misuka} but struggle to generate a floorplan from scratch. Without a precise initial guess, which is unavailable in practical setups, DRT methods are prone to getting stuck in local minima, unable to "grow" walls where none were initialized.
\C \head{Signal Generative Models} A parallel line of research leverages generative models to synthesize radio \cite{chi2024rf, chen2023rf} or acoustic maps \cite{miotello2024reconstruction, ratnarajah2022fast, lyu2025temporal}. They utilize conditional inputs, such as visual images \cite{chen2024rfcanvas, lan2025building} or 3D point clouds \cite{park2025diffusion}, to predict signal distributions. These works focus on forward signal synthesis rather than inverse geometric inference from sparse passive measurements.
\D \head{Acoustic Ranging and Localization} Other lines of work focus on the ranging and localization \cite{mao2020deeprange, wang2021mavl, shen2020voice, wang2020symphony, cai2024locating, chen2023voicemap, liu2024soundflower, fu2024pushing, zhang2023addressing}. They analyze reflections to track device motion or pinpoint sound sources, where they typically treat multipath reflections as nuisance parameters to be filtered, or strictly as constraints to localize a specific point source. While some works \cite{el20173d, gao2022room, antonacci2012inference, yeon2024rgi, shih2019can} attempt to estimate wall distances, they often rely on simplified signal models, require large microphone arrays \cite{dokmanic2013acoustic} or assume simplified rooms without any furniture \cite{rajapaksha2016geometrical, wang2021mavl, yeon2024echoscan}. These constraints render them impractical for recovering complex residential floorplans using commodity hardware.

\head{Modeling the Room Geometry} We review existing approaches in two primary categories:
\A \head{Visual Methods} Vision-based approaches represent the floormap as rasterized segmentation masks \cite{liu2018floornet, nauata2020house}, vectorized planar graphs \cite{chen2019floor}, or geometric primitives (\eg, corners and edges) \cite{liu2024polyroom, liu2025cage}.
However, these models rely heavily on dense, semantic-rich inputs~\cite{jiang2022lgt, wang2025vggt, xu2024fri, usman2024sketch}. They cannot be applied directly to acoustics, as our measurements lack explicit vision-like spatial features.
\B \head{Non-Visual Methods} Recent advances infer floormap from numerous non-visual sources, including acoustics \cite{meng2022batmapper, yeon2024echoscan, zhou2017batmapper, hao2026acoustic}, RF radars \cite{zhou2025rise, chen2023environment}, and user trajectories \cite{mura2021walk2map}.
However, these approaches face three fundamental barriers to ubiquitous deployment. First, they predominantly rely on active scanning. SLAM-based systems \cite{krekovic2016echoslam, evers2018acoustic, dong2019pair, lai2025radar, xu2020edge, xu2022swarmmap} leverage moving agents to triangulate landmarks. Crowdsourcing systems \cite{pradhan2018smartphone, gao2014jigsaw, zhou2017batmapper, yang2012locating, ye2014b, gao2016multi} require users to walk along room boundaries to trace the room shape. These prevent their large-scale, automated deployment in residential settings.
Second, works using RF radars \cite{zhou2025rise, khan2020rfmap, yue2022cornerradar} are constrained by the ubiquity, hardware directionality, and specular reflections. Unlike omnidirectional smart speakers, commercial radars suffer from a limited field of view due to directional beamforming.
Third, recent acoustic inverse rendering \cite{hao2026acoustic} estimates single-viewpoint panoramic depth rather than a full floorplan, relying on specialized First-Order Ambisonics arrays for directional accuracy. In contrast, \sysname recovers complete top-down floorplans including occluded boundaries on commodity planar arrays via multi-view aggregations.

\section{Discussions and Future Work}
\head{Privacy} While \sysname opportunistically reuses the recordings of in-situ smart speakers, such devices have already become deeply entrenched as ubiquitous domestic infrastructure, indicating a practical acceptance of this acoustic presence. Compared to vision-based mapping, our acoustic-only paradigm poses significantly lower privacy risks. Moving forward, we plan to develop lightweight algorithms that run entirely on-device.

\head{Home-Level Reconstruction}
As a pioneering work, \sysname is for room-level floormap reconstruction.
We envision two opportunities for expanding \sysname to home-level solution. First, as increasing families own multiple acoustic devices at home \cite{InfiniteDial2024}, future systems could orchestrate a distributed acoustic mesh, collaboratively merging local room geometries into a global layout. Second, by augmenting acoustics with ubiquitous RF signals like Wi-Fi, a joint system could resolve inter-room topologies and seamlessly extend spatial intelligence across the entire home.

\head{Ambient Sound Sources}
While our source-augmented evaluation in \fig\ref{fig:sound_source} shows that \sysname effectively exploits individual everyday excitations such as speech, music, and household sounds even without a reference signal, real homes can contain overlapping concurrent sound events. Future work can integrate foundational audio models to disentangle simultaneous ambient events and turn complex multi-source backgrounds into continuous spatial beacons.

\head{Combination with DRT}
Recent DRT digital-twin systems \cite{chen2025invertwin, lan2025building} primarily optimize acoustic materials on known layouts. \sysname provides the missing structural initialization in unseen
rooms, enabling future closed-loop joint optimization of geometry and materials.

\head{Signal Field Synthesis} Existing methods leverage ray tracing \cite{ma2024automs} or neural rendering \cite{lan2024acoustic} to reconstruct the signal field. \sysname provides a new paradigm without exhaustively traversing the space. As shown in \fig\ref{fig:sound_field_res}, it enables high-fidelity signal field rendering from in-situ observations. Future work can explore the advanced usage of \sysname.

\head{3D Floorplan} Due to the limited size of the COTS smart speakers, the elevation is inherently ambiguous. To recover the 3D floorplan, future work can resort to multi-modality methods that provide richer spatial semantics.

\section{Conclusion}

In this paper, we present \sysname, the first-of-its-kind system that repurposes in-situ COTS smart speakers into a scalable neural floorplan inference solution. At the heart of \sysname, we formulate this ill-posed inverse problem into a physics-guided conditional generation problem. We design a dedicated proxy network and PG-LDM to represent the acoustic physics likelihood and geometry prior. Meanwhile, we develop systematic methods to boost the reliability under unseen environments. We achieve 0.83 SSIM in furnished rooms. We envision \sysname will open up many new directions to boost the spatial intelligence.

%% file: appendix.tex
\newpage
\appendix

\begin{figure}[t]
    \centering
    \includegraphics[width=\linewidth]{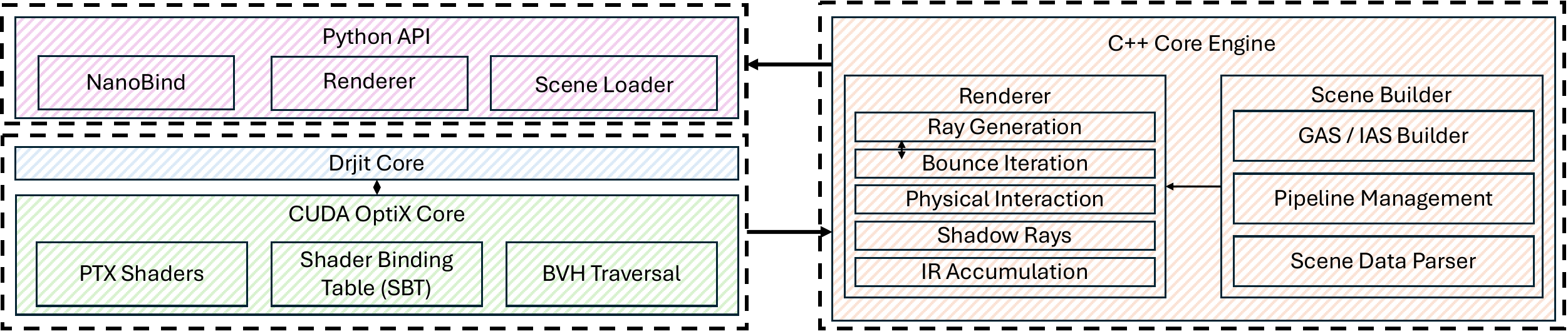}
    \caption{Framework of \enginename}
    \label{fig:art_frame}
\end{figure}

\section{Acoustic Data Engine}
\label{app:data_engine}

\subsection{Acoustic Physics}
The sound propagation indoors is fundamentally determined by the interactions between acoustic waves and the geometrical structure of the space, namely the walls, floors, and large objects such as furniture. These interactions can generally be classified into a rich tapestry of acoustic effects, \ie, reflection, diffusion, and absorption \cite{lyu2025ase, kuttruff2016room}. Reflections occur as sound waves bounce off major surfaces. Diffusion further redistributes sound energy as waves interact with irregular surfaces or smaller obstacles.
Collectively, these phenomena dictate the complex way in which sound reverberates and decays between any two points within the room. For a given interface, the degree of sound reflection is characterized by the $r$ while the absorption coefficient $\alpha$ quantifies the fraction of incident sound energy not reflected, which is written as
\(
    \alpha = 1 - |r|^2.
\)
These coefficients are functions of both the angle of incidence and the physical properties of the materials. According to Fresnel's law~\cite{wikipediafresnel}, the amplitude reflection coefficient for an acoustic wave incident upon a boundary at angle $\theta_1$ relative to the normal is given by
\[
    r = \frac{Z\cos\theta_1 - Z_0 \cos\theta_2}{Z\cos\theta_1 + Z_0 \cos\theta_2},
\]
where $Z_0$ and $Z$ denote the acoustic impedance of the two adjoining media, and $\theta_2$ is the transmission angle determined through Snell’s law. In real-world scenarios, the surface is not smooth at all, therefore the sound waves will diffuse over scattered directions. To account for the scattering, the reflected energy can be further partitioned as
\(
    |r|^2 = (1-s)|r|^2 + s|r|^2,
\)
where $s$ is the diffusion coefficient. Here, $(1-s)|r|^2$ is the the portion of energy reflected specularly, while $s|r|^2$ is the portion redistributed via diffusion. The angular distribution of the diffused energy is often modeled using the Lambertian law, \ie,
\[
    P_{\mathrm{diff}}(\theta) = \frac{\cos\theta}{\pi}
\]
where $P_{\mathrm{diff}}(\theta)$ is the probability density function for diffuse reflection as a function of angle from the surface normal.

\subsection{Existing Engine} While various simulators exist, they fundamentally fall short of the requirements for our pipeline. Traditional tools like PyRoomAcoustics \cite{scheibler2018pyroomacoustics} lack complex 3D mesh support and are entirely non-differentiable. Visual simulators like Habitat-sim \cite{savva2019habitat} offer limited acoustic mesh imports and completely neglect speaker orientations.
On the other hand, recent differentiable ray tracers such as Sionna \cite{hoydis2023sionna} and its acoustic adaptation, AcoustiX \cite{lan2024acoustic}, have emerged. However, Sionna is fundamentally designed for Electromagnetic (EM) wave propagation. To force an EM engine to simulate sound, AcoustiX resorts to severe heuristic patches. First, to bypass EM's polarization dependence, it computes reflection coefficients from an artificially mapped permittivity, entirely discarding the angle of incidence. Second, rather than accurately tracking wave dispersion, it applies a post-hoc time-domain Gaussian or Sinc kernel to artificially sculpt the frequency envelope. Most critically, it randomly flips the phase of arriving rays, which destroys the deterministic phase coherence essential for true acoustic interference.
Consequently, these compromises lead to severe macroscopic physical distortions. As shown in \fig\ref{fig: rt60}, when measuring the  Energy Decay Curve (EDC) of a standard room, AcoustiX exhibits a significantly distorted decay trajectory with $r^2=0.90$, failing to conform to theoretical energy decay. Furthermore, across standard reverberation time (T60) measurements, AcoustiX drastically overestimates the decay time. Therefore, while designed for neural acoustic rendering, it fundamentally fails to provide the high-fidelity acoustic priors required by \sysname.

\begin{figure}[t]
    \centering
\includegraphics[width=\linewidth]{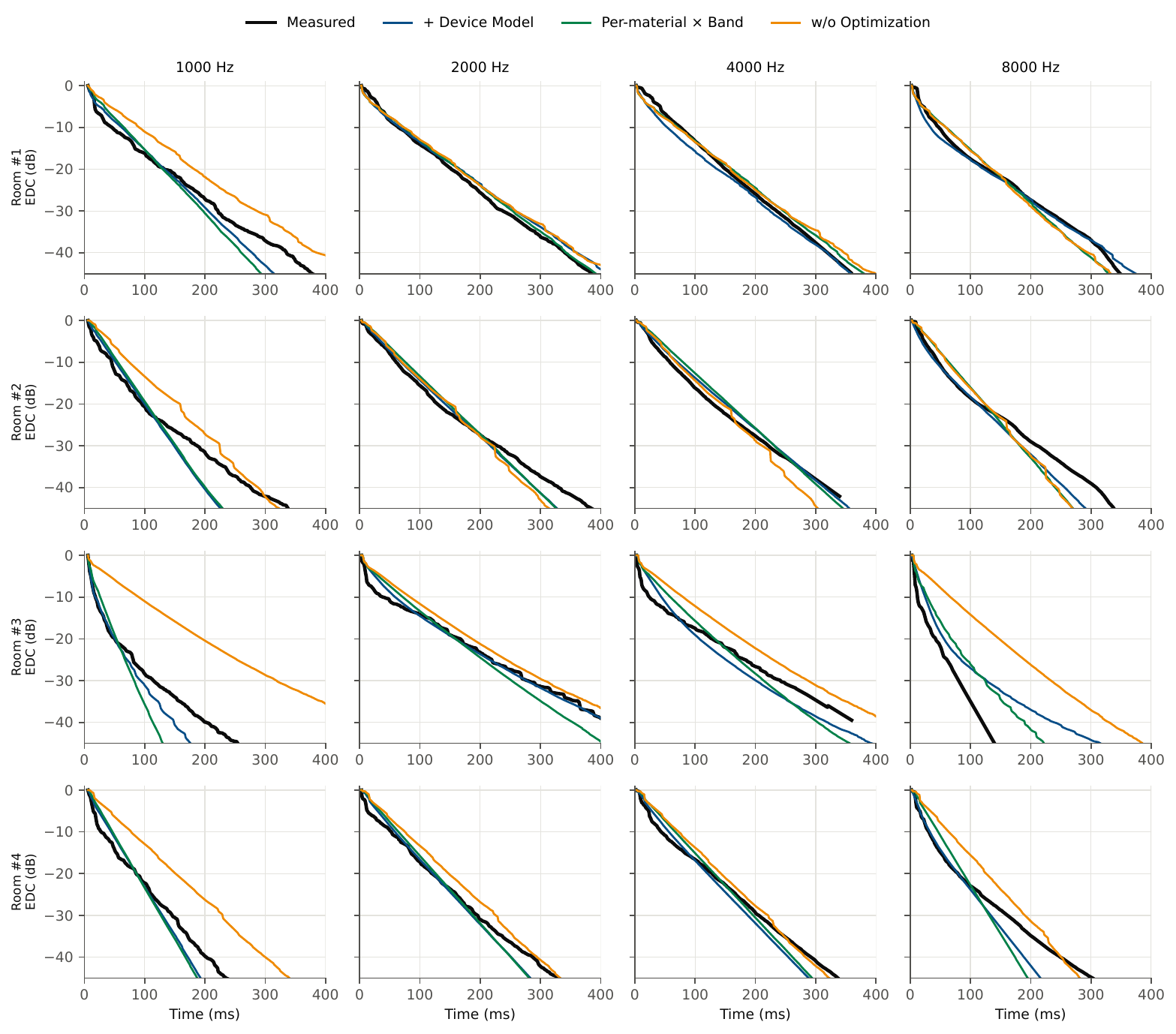}
    \caption{EDC Curve of Sim2real Optimization}
    \label{fig:sim2real}
\end{figure}

\begin{figure}[t]
    \centering
    \includegraphics[width=\linewidth]{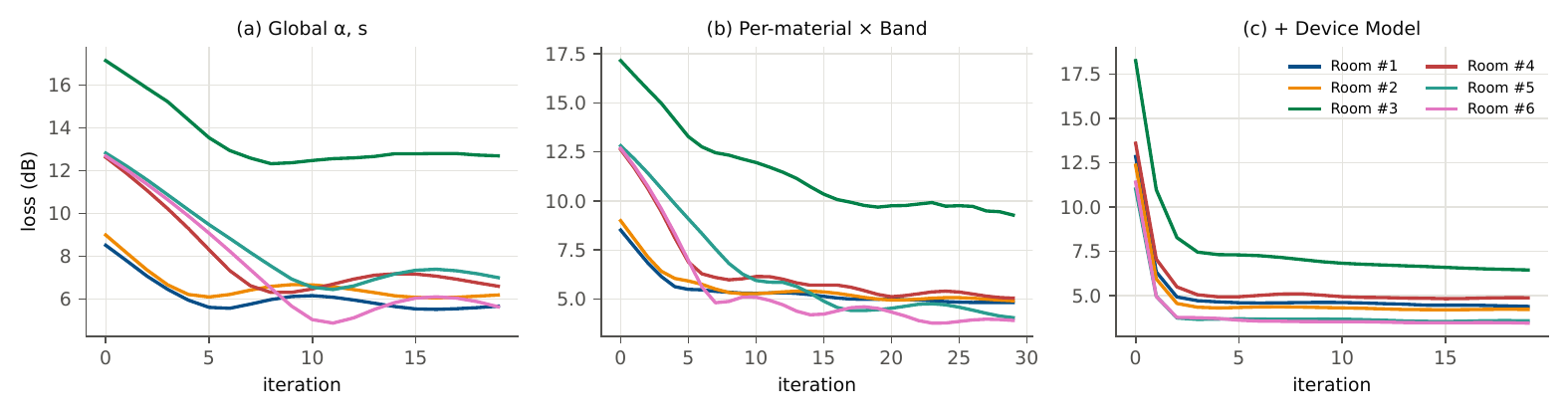}
    \caption{Loss vs. Iteration in Sim2Real Optimization}
    \label{fig:sim2real_loss}
\end{figure}

\begin{figure}[t]
    \centering
    \includegraphics[width=\linewidth]{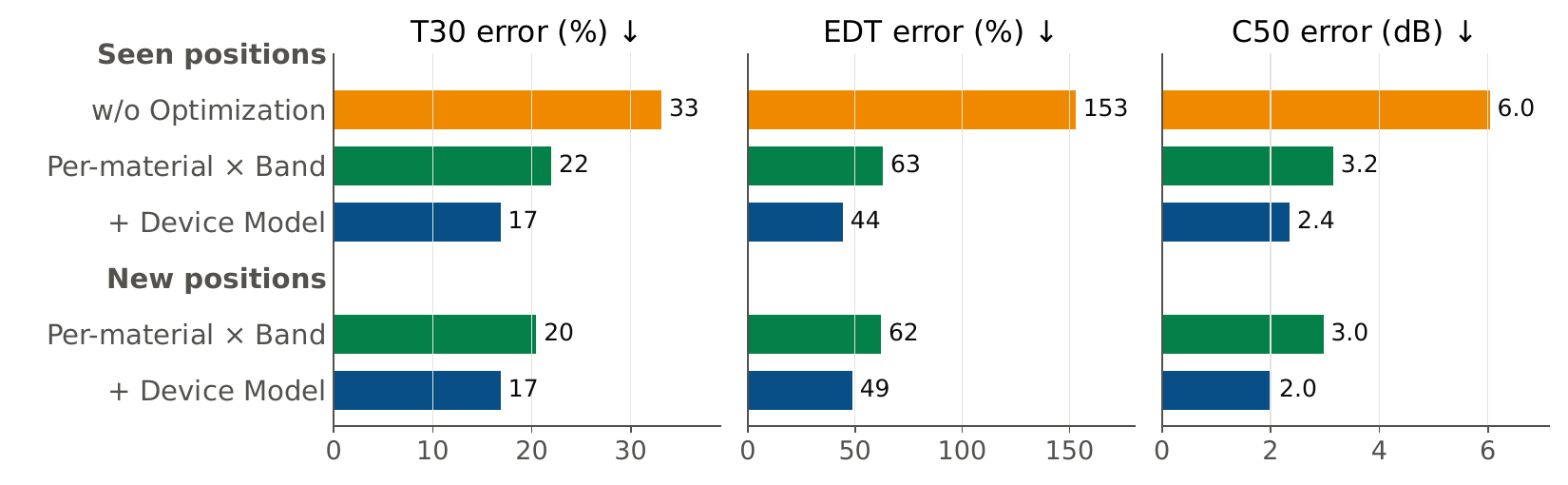}
    \caption{Quantitative Results of Sim2Real Optimization}
    \label{fig:sim2real_quant}
\end{figure}

\subsection{Design}

To address the aforementioned limitations, we introduce \enginename. This system is a custom built differentiable ray tracing engine tailored for acoustic physics simulations. As illustrated in \fig\ref{fig:art_frame}, the architecture operates on a synergy between the OptiX \cite{parker2010optix} for hardware accelerated geometric queries and the DrJit framework \cite{jakob2022dr} for automatic differentiation and Just In Time compilation. The system parses scene boundary representations into a Bounding Volume Hierarchy (BVH) to accelerate spatial intersections. Concurrently, it registers material properties, specifically the frequency dependent boundary absorption and surface scattering coefficients, as explicit differentiable variables. This integration enables the computation of gradient flows from the final simulated acoustic response back to the physical material parameters of the scene during the forward rendering pass.

The simulation initiates by sampling primary ray directions from the sound source.
For visible paths, the initial acoustic energy is attenuated following the inverse square law to model natural spherical geometric spreading. The arrival time is determined by the propagation distance and this continuous time value is mapped to a discrete temporal index.
As the rays traverse the environment and intersect with scene geometry, the engine evaluates the material interaction at each hit point. The acoustic energy of a given ray is reduced by a fraction dictated by the associated boundary absorption coefficient. To model surface irregularities, the engine employs a probabilistic reflection model guided by the surface scattering coefficient. By drawing random floating point samples, the engine determines whether a ray undergoes a pure specular reflection, where the outgoing vector is mirrored across the surface normal, or a diffuse reflection, where a new outgoing direction is sampled within a local coordinate frame oriented around the surface normal. This mechanism simulates the complex wave scattering behavior characteristic of architectural environments.

At every boundary intersection, \enginename evaluates the intermediate reflection contribution to all listener positions. The engine casts secondary shadow rays from the current boundary hit point towards the microphones to perform occlusion tests. If the path is clear, the physical acoustic contribution is computed by combining the residual ray energy, the attenuation from further geometric distance spreading, and the modulation from the Lambert cosine law. This cosine term is derived from the dot product between the surface normal and the normalized direction vector pointing towards the listener. The total time of flight, which accumulates the propagation time of previous bounces and the final shadow ray segment, dictates the discrete time bin for this specific multipath reflection. The resulting energy values are then populated into a global impulse response buffer using differentiable scatter and add operations. This deterministic accumulation preserves the structural envelope and the temporal phase relationship of the reflections without relying on artificial phase randomization techniques.

Simulating realistic room acoustics necessitates capturing the extensive late reverberation tail, which involves tracking thousands of successive recursive bounces. To bound the computational complexity without introducing statistical bias from arbitrary depth truncation thresholds, the engine implements a Russian Roulette path termination algorithm \cite{rath2022ears}. Once a ray trajectory exceeds a predefined minimum bounce depth limit, its survival probability is evaluated as a function of its remaining acoustic energy. Rays that fall below this probability threshold are terminated to release graphical processing unit resources. Conversely, the paths that survive this evaluation have their carried energy scaled upward by the inverse of their survival probability. This structural adjustment maintains an unbiased statistical estimator for the macroscopic thermodynamic energy decay within the simulated space. Consequently, as demonstrated in \fig\ref{fig: rt60}, the acoustic measurements synthesized by \enginename correspond with theoretical Energy Decay Curve trajectories and standard T60 reverberation metrics.

\subsection{Sim-to-Real Optimization}
\label{app:sim2real_opt}
Default simulated renders diverge from commodity hardware recordings due to frequency-dependent surface acoustics and unmodeled speaker-microphone coupling. To bridge this gap without manual tuning, we calibrate six semantic material classes across six octave frequency bands from 250\,Hz to 8\,kHz alongside shared hardware gains and direct-path coupling by differentiating end-to-end through \enginename.

\head{Differentiable Ray Tracing Mechanism}
Standard acoustic ray tracing is non-differentiable with respect to surface scattering $s$ because selecting between diffuse and specular reflection relies on a discrete Bernoulli test $r < s$, which yields zero pathwise gradient. Energy-based Russian Roulette similarly introduces discrete termination events invisible to automatic differentiation. During calibration, \enginename removes both discontinuities by decoupling ray paths from material parameters. Specifically, we disable energy-dependent termination and sample each bounce's diffuse or specular lobe from a fixed proposal probability $q$, carrying the unbiased importance weight into path throughput:
\begin{equation}
w_j(s) =
\begin{cases}
s / q, & \text{diffuse bounce}, \\
(1 - s) / (1 - q), & \text{specular bounce}.
\end{cases}
\end{equation}
Because ray trajectories and arrival bins $\tau_{p,k}$ no longer depend on materials, all six octave bands can reuse a single ray trace, and the energy $E_{p,k}$ deposited at bounce $k$ of path $p$ becomes a smooth product:
\begin{equation}
E_{p,k} = E_0 \frac{\cos\theta_k}{\pi r_k^2}
\prod_{j=1}^{k} (1 - \alpha_{m_j})
\prod_{j=1}^{k-1} w_j(s_{m_j}).
\end{equation}
Here $m_j$ denotes the material class hit at bounce $j$, and the importance weight applies strictly to continuation bounces before the listener connection at bounce $k$.

\head{Partial Derivatives and Backpropagation}
Accumulating all visible path contributions into discrete time bins yields the simulated band energy $E_{c,b}[t]$, which is combined with air attenuation, octave filter kernels, shared device gain, direct-path coupling, and measured noise floor to compute a composite acoustic loss $\mathcal{L}_{\text{cal}}$ over reverberant EDC, early 50\,ms envelope, and clarity $C_{50}$. During backpropagation, PyTorch first computes the adjoint gradient $g_{c,b}[t] = \partial \mathcal{L}_{\text{cal}} / \partial E_{c,b}[t]$ along with gradients for the shared device parameters. We then pass $g_{c,b}$ into the DrJit autodiff graph of \enginename, which applies the chain rule through scatter-add accumulation to obtain exact material derivatives for each class $m$ and band $b$:
\begin{align}
\frac{\partial \mathcal{L}_{\text{cal}}}{\partial \alpha_{m,b}}
&= -\sum_{(p,k)} g_{c,b}[\tau_{p,k}]
\frac{n_{p,k}(m)}{1 - \alpha_{m,b}} E_{p,k}, \\
\frac{\partial \mathcal{L}_{\text{cal}}}{\partial s_{m,b}}
&= \sum_{(p,k)} g_{c,b}[\tau_{p,k}] E_{p,k} \nonumber \\
&\quad \times \left(\frac{n_{p,k}^{\text{d}}(m)}{s_{m,b}}
- \frac{n_{p,k}^{\text{s}}(m)}{1 - s_{m,b}}\right),
\end{align}
where $n_{p,k}(m)$ counts hits on material $m$ along path $p$ up to bounce $k$, while $n_{p,k}^{\text{d}}(m)$ and $n_{p,k}^{\text{s}}(m)$ count diffuse and specular continuation bounces on material $m$ prior to bounce $k$. Both $\alpha_{m,b}$ and $s_{m,b}$ are updated in logit space via bounded sigmoids within 0.01 to 0.95 using Adam with fixed ray seeds across iterations, ensuring low-variance physical gradients.

\head{Optimization Results and Analysis}
\fig\ref{fig:sim2real_loss} compares convergence across three progressively richer parameterizations. Fitting a single global absorption and scattering pair stalls at a high loss floor between 6 and 12\,dB because one wideband scalar cannot reconcile frequency-dependent decay across heterogeneous surfaces. Decoupling parameters per material class and octave band steadily lowers loss across all rooms, dropping Room \#3 from above 17\,dB to below 10\,dB. Adding the shared device model yields the sharpest gain, converging within roughly 5 iterations to a much lower floor of 3.5 to 6.5\,dB, which shows that unmodeled hardware coupling and band coloration drive a major portion of early-reflection mismatch.

\fig\ref{fig:sim2real} confirms this behavior across 1000 to 8000\,Hz EDC trajectories. Uncalibrated renders systematically decay too slowly and miss the sharp early drop of real rooms such as Room \#3 and Room \#4, whereas joint material and device calibration aligns both the initial decay knee and late reverberant tail across bands. Quantitatively in \fig\ref{fig:sim2real_quant}, per-material multi-band calibration reduces T30 error by 33.3\%, Early Decay Time (EDT) error by 58.8\%, and $C_{50}$ error by 46.7\%. Adding the device model brings total error reductions to 48.5\% for T30, 71.2\% for EDT, and 60.0\% for $C_{50}$. Crucially, these gains transfer to new unseen positions within each room with virtually zero degradation at 17\% T30 error, 49\% EDT error, and 2.0\,dB $C_{50}$ error, verifying that differentiable optimization recovers genuine physical room and hardware properties rather than overfitting individual measurement spots.

\section{Training Implementation Details}
\label{app:train_detail}
\head{Noise Scheduling Strategy} We leverage the DDIM \cite{song2020denoising} scheduler to orchestrate the diffusion process. During training, the forward process is discretized into $T=1000$ steps. To prevent the critical geometric structures from being prematurely destroyed during the early forward steps, we adopt a cosine noise schedule \texttt{squaredcos\_cap\_v2} \cite{von-platen-etal-2022-diffusers} with the variance parameter \(\beta\) progressing from 1e-4 to 1e-2. We employ Classifier-Free Guidance (CFG) \cite{ho2022classifier} during the diffusion process. During training, we randomly drop the acoustic proxy conditions with a probability of 0.1. During inference, we extrapolate the predicted noise towards the conditional prediction using a scale of 1.0.

\head{Training} The model is trained across multiple GPUs using DDP and \texttt{bf16} mixed precision. We optimize the network using AdamW, with a learning rate of 2e-4 and decay of 1e-2. We incorporate a Cosine Annealing learning rate scheduler with $\eta_{\min}=10^{-6}$. We apply gradient norm clipping at 1.0 and maintain an Exponential Moving Average (EMA) of the model weights with a decay rate of 0.9999.

\head{Proxy Model Loss Design} We optimize the proxy model with a multi-task objective by summing the weighted MSE loss for AoA, distance and step length estimation, reflection loss $\mathcal{L}_{\text{r}}$, cross-entropy of room type classification, occupancy loss $\mathcal{L}_{O}$ and RIR loss $\mathcal{L}_{rir}$.
Here, $\mathcal{L}_{\text{r}}$ is a weighted sum of wall angle and distance MSE loss as well as the BCE loss for the wall mask;
$\mathcal{L}_{O}$ is the sum of Dice loss, IoU loss and BCE loss for the occupancy mask; and $\mathcal{L}_{rir}$ is the sum of MSE loss of RIR waveforms as well as energy decay curves.

\head{Geometry Prior Loss Design}
We optimize the VAE using the combination of reconstruction loss, Learned Perceptual Image Patch Similarity loss \cite{zhang2018perceptual} and KL-divergence \cite{kl-divergence} on SDF. For the reconstruction loss, it is composed of MSE loss, L1 loss, Edge-Focused MSE loss, Eikonal loss \cite{eikonal} and Sobel loss. We also incorporate an adversarial loss from the discriminator to further regularize the geometry prior.

\section{Proof of Lemma 3}
\label{app:lemma3_proof}
\begin{proof}
    We compute the gradient of the score function:
    \begin{equation*}
    \begin{aligned}
       \nabla_{z_t}  s
       &= \nabla_{z_t}  \log \frac{p_t(\mathcal{O}_c, S_\text{obs}|z_t)\cdot p_t(z_t)}{p_t(\mathcal{O}_c, S_\text{obs})} \\
       &= \nabla_{z_t} \left[\log p_t(z_t) +  \log p_t(\mathcal{O}_c, S_\text{obs}|z_t)\right]\\
       & \triangleq \nabla_{z_t} \mathcal{G} + \nabla_{z_t} \mathcal{P}.
    \end{aligned}
    \end{equation*}
    The first term \(\nabla_{z_t} \mathcal{G}\) refers to the geometry prior, which constrains the $z_t$ to a valid floormap. Regarding the second term \(\nabla_{z_t} \mathcal{P}\), although \(\mathcal{O}_c\) is generated from \(S_\text{obs}\), they represent different conditions. The proxy condition \(\mathcal{O}_c\) is the explicit spatial prior, where the acoustic observations \(S_\text{obs}\) are used as implicit global acoustic features. To this end, we can further decompose the second term as
    \(\nabla_{z_t} \mathcal{P} \approx \nabla_{z_t} \left[\log p_t(\mathcal{O}_c|z_t) + \log p_t( S_\text{obs}|z_t)\right]
            \triangleq \nabla_{z_t} \mathcal{P}_{\text{spatial}} + \nabla_{z_t}\mathcal{P}_\text{match}.\)
    Here, the first term regularizes the spatial connection with $z_t$ and \(\mathcal{O}_c\) while the second term stresses the matching between \(S_\text{obs}\) and \(z_t\).
    The optimal noise predictor $\epsilon^{\star}_{\theta}$ is known to approximate the conditional score function of the data distribution,
    \begin{equation*}
        \begin{aligned}
            \boldsymbol{\epsilon}_\theta^*(\mathbf{z}_t, t, \mathcal{O}_c, S_\text{obs}) &\approx -\sigma_t \nabla_{\mathbf{z}_t} s(z_t, \mathcal{O}_c, S_\text{obs}) \\
            &\approx -\sigma_t \nabla_{\mathbf{z}_t}\left(\mathcal{G} + \mathcal{P}_{\text{spatial}} + \mathcal{P}_\text{match}\right).
        \end{aligned}
    \end{equation*}
    Therefore, the model jointly optimizes the three goals.
\end{proof}